\documentclass[12pt,letterpaper]{article}
\usepackage[hmargin=1.279in,top=1.275in,bottom=1.275in,includefoot,footskip=20pt]{geometry}
\usepackage[T1]{fontenc}
\usepackage{lmodern,microtype}
\usepackage{amsmath,amssymb,amsthm,mathtools}
\usepackage{booktabs,array,graphicx,xcolor,pgfplots,enumitem,needspace}
\usepackage[colorlinks=true,linkcolor=blue!40!black,citecolor=blue!40!black,urlcolor=blue!40!black,hypertexnames=false]{hyperref}
\microtypesetup{protrusion=false}
\setlist[enumerate]{leftmargin=1.95em,topsep=4pt,itemsep=3pt,parsep=0pt}
\makeatletter
\renewenvironment{thebibliography}[1]
  {\section*{\refname}\addcontentsline{toc}{section}{\refname}%
   \list{}{\setlength{\leftmargin}{1.25em}%
    \setlength{\itemindent}{-\leftmargin}\setlength{\labelwidth}{0pt}%
    \setlength{\labelsep}{0pt}\setlength{\itemsep}{2pt}\setlength{\parsep}{0pt}}%
    \renewcommand\@biblabel[1]{}\sloppy\interlinepenalty=10000}
  {\endlist}
\renewcommand\section{\@startsection{section}{1}{\z@}%
  {-14pt plus -3pt minus -2pt}{6pt plus 1pt}{\normalfont\large\bfseries}}
\renewcommand\subsection{\@startsection{subsection}{2}{\z@}%
  {-11pt plus -2pt minus -1pt}{4pt plus 1pt}{\normalfont\normalsize\bfseries}}
\renewcommand\paragraph{\@startsection{paragraph}{4}{\z@}%
  {-8pt plus -2pt minus -1pt}{-0.6em}{\normalfont\normalsize\bfseries}}
\makeatother
\AtBeginDocument{%
  \setlength{\abovedisplayskip}{6pt plus 2pt minus 2pt}%
  \setlength{\belowdisplayskip}{6pt plus 2pt minus 2pt}%
  \setlength{\abovedisplayshortskip}{3pt plus 1pt}%
  \setlength{\belowdisplayshortskip}{4pt plus 1pt}}
\newcommand{\E}{\mathbb E}
\newcommand{\F}{\mathcal F}
\newcommand{\G}{\mathcal G}

\newcommand{\one}{\mathbf1}
\newcommand{\R}{\mathbb R}
\newcommand{\tht}{\boldsymbol\theta}

\newtheoremstyle{result}{5pt}{5pt}{\itshape}{}{\bfseries}{.}{.55em}{}
\newtheoremstyle{statement}{5pt}{5pt}{}{}{\bfseries}{.}{.55em}{}
\theoremstyle{result}
\newtheorem{theorem}{Theorem}
\newtheorem{proposition}{Proposition}
\newtheorem{lemma}{Lemma}
\newtheorem{corollary}{Corollary}

\pgfplotsset{compat=1.17,scaled ticks=false}
\hypersetup{pdftitle={When Does Debt Distort Experimentation?},pdfauthor={Gustavo Manso}}

\theoremstyle{statement}\newtheorem{example}{Example}
\newtheorem{assumption}{Assumption}

\title{When Does Debt Distort Experimentation?}
\author{Gustavo Manso\thanks{\raggedright Haas School of Business, University of California, Berkeley. Email:~\href{mailto:manso@berkeley.edu}{manso@berkeley.edu}. I thank Anat Admati, Darrell Duffie, Hayne Leland, Alejandro Rivera and Ilya Strebulaev for helpful conversations.}}
\date{December 2026}

\begin{document}
\maketitle
\begin{abstract}
\noindent
A levered firm chooses which projects to run, earning cash flow and learning. Under perpetual debt and any technology, shareholders sacrifice production only to raise their default option's value, and the loss equals its expected appreciation. In the classical bandit no policy raises that value, so perpetual debt changes when shareholders stop, not which experiment the firm runs. Only one other class of technologies guarantees that no policy raises it: free switching among opportunities that evolve regardless of use. With $N$ independent rested projects and additive exit and entry fees, the sharp loss bound is $N$ times the largest fee, discounted from default. With free switching and bounded nonnegative cash flows, the loss is at most proportional to idle projects' speed and distance from independence. Every other debt schedule distorts some classical bandit, though with nonnegative cash flows a bond's loss there vanishes as maturity lengthens.

\end{abstract}
\clearpage

\section{Introduction}\label{sec:intro}

Debt can distort investment in opposite directions. Equityholders who
do not bear the full cost of failure may choose too much risk;
equityholders who share investment gains with creditors may invest too
little. These are the asset-substitution and debt-overhang mechanisms of
Jensen and Meckling (1976) and Myers (1977). This paper asks whether debt
distorts experimentation: which project a firm works on when operation
produces both current cash flow and information about future returns.

Both mechanisms suggest that it should. Shareholders hold an option to default, and an experiment is a choice of how much news arrives and when, so one expects them to prefer the experiment with the more dispersed outcomes, as in asset substitution, or to neglect an experiment whose payoff would come after default, as in debt overhang. And learning is irreversible even when switching is free. A firm cannot undo yesterday's trial or recover the information it would have obtained from testing a different project. Creditors who take over at default can make the best use of what they inherit, but they inherit what shareholders chose to learn.

We find that in the classical model of experimentation, the multi-armed bandit, a perpetual coupon causes neither distortion: debt changes when shareholders stop, not which experiment they run. The result has a converse. Describe a class of technologies by its switching fees, by the speeds at which its idle projects change, and by whether its projects may share news. Only one other such class has this property, the one in which opportunities evolve and are observed regardless of what the firm operates; in every other class some firm loses production. We bound how much. With independent rested projects and exit and entry fees, the loss is at most proportional to the largest switching fee. With free switching and bounded nonnegative cash flows, it is at most proportional to the speed of idle projects and the dependence among projects. These orders cannot be improved.

The answer turns on the option to default. Equity is worth the unlevered firm, less a riskless perpetuity, plus that option, as in Merton (1974). An operating and default policy can cost production more than it costs shareholders only by raising the option's discounted value between issue and handover, and along shareholders' best policy the production lost by any date equals the option's expected appreciation by that date (Proposition~\ref{prop:option}). Shareholders therefore run the wrong experiment only when it makes their option to default more valuable, and debt is neutral when no operating choice can do so. The comparison extends the one Manso (2008) uses for investment that can be reversed at no cost.

In the classical bandit problem no operating choice can raise the option's discounted value. Projects are independent, a project changes only while the firm works on it, and switching is free. A business whose cash flow follows a geometric Brownian motion, as in Leland (1994), is such a project when it stands still while idle; a trial that may succeed is another. In this class every operating and default policy, optimal or not, loses at most as much production as it costs shareholders (Theorem~\ref{thm:main}). The same holds in the other class, the reversible-investment benchmark of Manso (2008).

Shareholders choose which projects to run and when to stop paying the debt. With a consol, default saves them the same amount at every date, the capitalized coupon, so their problem can be rewritten as the unlevered firm's problem with a right to retire for that amount. No other debt schedule allows this. Whittle (1980) shows that a right to retire leaves the ranking of projects by their Gittins indices unchanged. It is therefore optimal for shareholders to run projects in the unlevered firm's order until default. Creditors continue in that order, so no production is lost. Theorem~\ref{thm:main} covers every policy, not only optimal ones. This needs a new argument, which shows that no policy raises the option's discounted value, even when effort is shared among projects. It starts from the product formula for the value of the retirement option (Whittle 1980; El Karoui and Karatzas 1997). On each project's path, the first opportunity to retire at or after handover can come no earlier than the first opportunity from issue. Since work on the projects adds up to calendar time, this comparison bounds the discounted option under any order of work (Lemma~\ref{lem:path} in Appendix~\ref{app:neutralproof}). Optimality of the index rule does not give this inequality, and the bound for idle projects (Section~\ref{sec:bounds}) and the maturity result (Section~\ref{sec:maturity}) build on it.

In the classical bandit, because debt changes only when shareholders stop, debt is priced from each project's stand-alone discount factor to retirement (Corollary~\ref{cor:price}). The trade-off theory of Leland (1994) then carries over to an experimenting firm: with taxes and bankruptcy costs, the elasticity of the price of default with respect to the coupon, which governs leverage, adds up across projects (Supplement~\ref{app:leverage}).

Debt is neutral in no other class of technologies (Theorem~\ref{thm:converse}). Two frictions separate a firm from the classical bandit. Switching may be costly, so that the activity installed at default determines what creditors must spend to put the firm back to work. And an idle project may change: on its own, as when a business deteriorates while the firm experiments, or because news about one project changes what the firm knows about another. A perpetual coupon guarantees efficient experimentation across a class of technologies if and only if switching is free and either every idle project stands still and projects share no news, or every opportunity evolves regardless of the firm's choice.

Two firms with identical states, rates and idle speeds can differ in whether any coupon distorts them. Supplement~\ref{sec:firm} gives a test for finite Markov firms with free switching. Consider a put on the firm under efficient operation. Can a deviation raise its value enough to cover the lost production?

How much production is lost near the classical bandit? With independent rested projects and fees for leaving and entering, every equity optimum loses at most $N$ times the largest fee, discounted from default. This bound is sharp. With a business and a trial the loss cannot exceed the cost of one round trip, discounted from default (Theorem~\ref{thm:fees}).

When idle projects change, the order of work can move the option's value, but only as fast as idle projects move. Two numbers measure the friction: the largest total speed of the idle projects, relative to their speed when worked, and the distance of the projects from independence, a number between zero and one. With free switching and bounded nonnegative cash flows, the loss of every firm is at most three times the sum of the two numbers, in units of the capitalized value of its largest cash flow, however many projects it has and however often it receives news (Proposition~\ref{prop:idle}). The bound is of the right order.

At a bond's maturity, shareholders can pay its face and keep the firm or surrender it. The order of experiments can raise the value of this second option even in a classical bandit (Section~\ref{sec:maturity}). Among debt schedules fixed in advance, only a consol guarantees neutrality from issue across classical bandits. Tying repayment to firm value at maturity also fails to guarantee neutrality. In a classical bandit with nonnegative flows financed by a single bond, every equity optimum loses at most the larger of face and capitalized coupon, discounted from maturity. The loss also cannot exceed productive value less that value discounted from maturity. The first bound vanishes as maturity lengthens and the second as it shortens (Proposition~\ref{prop:debt-maturity}). For a classical bandit that refinances at each maturity on fixed terms, the bound on the loss also vanishes as maturity lengthens, but at a given amount borrowed a sequence of short loans can distort a firm that a consol leaves efficient (Supplement~\ref{app:refinancing}).

\paragraph*{Related literature.}
Manso (2008) shows that debt does not distort investment that can be reversed at no cost and bounds the loss by the cost of reversal. We ask the same two questions about experimentation, where today's choice determines what the firm will know. The proof of neutrality uses the index theory of Gittins (1979), which El Karoui and Karatzas (1997) and Bank and K\"uchler (2007) extend to continuous time, and the product formula of Whittle (1980) for a retirement option; El Karoui and Karatzas (1997) also give the formula in continuous time. Whittle uses the formula, and the expression it gives in his equation (20) for the loss from working first on one project, only to prove that the index rule is optimal. He does not compare what a policy costs at different retirement rewards. Our comparison credits the firm with its productive continuation when creditors take over. Weber (1992) bounds what an arbitrary policy loses relative to the index policy, in discrete time; we compare that loss with what the policy costs shareholders. Project clocks, as in the multiparameter formulation of Mandelbaum (1987) and Kaspi and Mandelbaum (1998), let effort be shared.

Banks and Sundaram (1994) show that switching costs obstruct project-by-project index policies. Our bound for exit and entry fees holds for any number of projects, even when no index describes the productive policy. Projects that change while idle make the productive problem a restless bandit (Whittle 1988), for which Proposition~\ref{prop:idle} bounds the loss from debt without an index. Lizzeri, Shmaya, and Yariv (2026) separate what the firm operates from what it learns about; the share of attention that can be directed away from the operated project is an idle speed in our model. Smith and Thompson (2008) study efficient ordering when drilling one prospect changes what is known about another, and Keller, Rady, and Cripps (2005) study experimentation when players learn from each other.

Bergemann and Hege (1998, 2005), Manso (2011), and Halac, Kartik, and Liu (2016) study contracts that finance and motivate experimentation. Both owners in our model have the same information and face the same real costs. They value the arrival of information differently because shareholders can hand over the firm.

Leland (1998) measures the agency cost of asset substitution when shareholders can raise the firm's risk after debt is issued, and Mello and Parsons (1992) and Childs, Mauer, and Ott (2005) measure how the conflict between shareholders and creditors changes operating and investment decisions; in D\'ecamps and Djembissi (2007) shareholders can switch irreversibly to a riskier, less profitable activity. Diamond and He (2014) show how debt maturity changes debt overhang; shorter debt curbs asset substitution in Leland and Toft (1996) and Cheng and Milbradt (2012), but encourages risk-taking in Della Seta, Morellec, and Zucchi (2020). Here shareholders choose which experiment to run, and debt that matures can distort that choice even in the classical bandit (Section~\ref{sec:maturity}).

Section~\ref{sec:model} sets out the model. Sections~\ref{sec:neutral}--\ref{sec:maturity} establish neutrality and its limits, bound productive losses and consider other debt schedules.

\section{Projects, debt, and productive loss}\label{sec:model}

A firm allocates its effort among $N\ge2$ projects and discounts at rate
$r>0$. Operation earns current cash flow and can change what the firm
will be able to produce later. A project may represent an established
business or an experiment whose state is a belief about its quality.
The productive comparison gives equity and creditors the same
technology, information and resource costs.

\subsection{Project clocks and reallocation}

Each project runs on its own clock. After $u$ units of its clock, project $i$ is in state $Z_i(u)$ and pays a net cash flow $g_i(Z_i(u))$ per unit of effort, which may be negative. The state may be a cash flow, as for a business, or a belief, as for an experiment. We call the path of $Z_i$ the project's \emph{local history}. The firm knows the joint probability law of the local histories, given the initial information, including every $Z_i(0)$. Projects may be Markov chains with finitely many states, diffusions, or diffusions with finitely many jumps in any period, provided they meet Assumption~\ref{ass:standing} below.

If the firm allocates fraction $a_i(t)$ of its effort to project $i$,
the project's local clock is
\begin{equation}\label{eq:mainclock}
 A_i(t)=\int_0^t[\theta_i+(1-\theta_i)a_i(s)]\,ds,
 \qquad a_i\ge0,\qquad\sum_i a_i=1,
\end{equation}
where $\theta_i\in[0,1]$ is the project's \emph{idle speed} and $\theta=(\theta_1,\ldots,\theta_N)$. At idle speed $\theta_i=0$, the project is \emph{rested}: its local
history advances only while operated. At $\theta_i=1$, it runs on
calendar time regardless of the firm's choice. Intermediate speeds
and mixtures of zero and unit speeds allow idle opportunities to
evolve while operation still affects their timing.

The firm observes each history as its clock runs. Even a rested project can change in the firm's eyes if news from another project reveals a shared quality. There is \emph{no cross-learning} if, at every deterministic vector of local ages, the other histories add nothing to the forecast of a project's future given its own history and initial information. This is equivalent to independence of the complete histories given initial information. Indeed, keep one age at zero and let the others tend to infinity. That history is independent of the others, and factoring successively gives joint independence. The converse follows by conditioning. Without cross-learning we require each rested project's flow to be bounded below and its history to bring no news at a foreseeable time (condition (QL) below).

A switch from activity $i$ to $j$ incurs a real cost
$K_{ij}\ge0$, with $K_{ii}=0$ and all entries finite. Finite instantaneous
sequences of switches are feasible, so the relevant cost is the \emph{effective fee}
\begin{equation}\label{eq:effective}
 d(i,j)=\min_{i=i_0\to\cdots\to i_q=j}
                 \sum_{\ell=0}^{q-1}K_{i_\ell i_{\ell+1}} .
\end{equation}
Switching is \emph{free} when $d(i,j)=0$ for every ordered pair. A \emph{classical bandit} is a firm whose projects are all rested and independent and whose switching is free.
Activities $i$ and $j$ belong to the same \emph{free class} when $d(i,j)=d(j,i)=0$. At each date one free class is \emph{installed}, and the firm divides its effort among the activities in that class: fractional effort represents time sharing within the class and pays no fee. A switch moves the firm to another class. All activities in a class have the same fees to and from every other activity, so it does not matter which of them we call the \emph{installed activity}. With free switching there is a single class, and effort can be divided among all projects; when every fee between distinct projects is positive, each class is a single project, and the firm works on one project at a time.
A policy may not make infinitely many costly switches in a finite time, and its expected discounted switching expenditure must be finite. The firm may be abandoned for good, and then pays nothing; default, in contrast, hands a working firm to creditors.

A policy chooses the effort shares, the switches and the date of default. It may use only what the firm has observed, and an independent randomization; the definition follows Assumption~\ref{ass:standing} below.

\begin{example}[A business and a trial]\label{sec:example}
The model allows any projects that meet Assumption~\ref{ass:standing} below; two serve as a running example. The \emph{business} pays a cash flow $x$ that follows a geometric Brownian motion on the business's own clock, with drift $\mu<r$ and volatility $\sigma>0$, as in Leland (1994). Run alone and forever, it is worth $x/(r-\mu)$. A \emph{trial} pays $a$ until it succeeds and $b>a$ afterward. It is good with probability $p$; a good trial succeeds at rate $\lambda$ per unit of time worked and a bad one never does, so that without a success the belief falls, $dp/du=-\lambda p(1-p)$ on the trial's clock.
\end{example}

\subsection{Debt, default, and the productive comparison}

Until Section~\ref{sec:maturity}, debt is a consol paying a fixed coupon $c\ge0$. Shareholders have
deep pockets and cover operating shortfalls until they default.
Creditors then inherit the state, information and installed activity
intact and operate efficiently. The benchmark has no taxes, bankruptcy losses, financing constraints or owner-specific costs.

Write $X_i(t)=Z_i(A_i(t))$ for the state of project $i$ at date $t$. The firm earns $g_i(X_i(t))$ per unit of effort on project $i$, and a project earns nothing while idle, whatever its idle speed. Under policy $\pi$, discounted operating receipts through $T$, net of switching expenditure, are
\[
 R_T^\pi=\int_0^Te^{-rt}\sum_{i=1}^Na_i(t)\,g_i(X_i(t))\,dt-C_T^\pi,
\]
where $C_T^\pi$ is the discounted switching expenditure through $T$: each switch that $\pi$ makes at a date $t\le T$, from installed activity $i$ to $j$, costs $e^{-rt}d(i,j)$. A switch at handover is charged exactly once. The \emph{productive value} $V$ is what the firm is worth to an owner without debt; the firm run by such an owner is the \emph{productive firm}. The \emph{retirement value} $W_M$ is what it is worth to an owner who collects $M$ on stopping:
\begin{equation}\label{eq:mainvalues}
 V=\sup_{\pi,T}\E[R_T^\pi],\qquad
 W_M=\sup_{\pi,T}\E[R_T^\pi+e^{-rT}M],\qquad M=\frac cr .
\end{equation}
Stopping in $V$ means abandonment; in the equity problem it means
default. Coupons paid before default have value $M(1-e^{-rT})$,
so optimal equity value is $S_c=W_M-M$.
The reward $M$ represents coupons avoided; it is not a payment to
shareholders at default.

Two numbers describe an admissible operating policy $\pi$ and default time $T$: what the pair costs shareholders, and what it costs in production. Its \emph{equity shortfall} and its \emph{productive loss} are
\begin{align}
 q^{\pi,T}&=W_M-\E[R_T^\pi+e^{-rT}M],\label{eq:mainq}\\
 \alpha^{\pi,T}&=V-\E[R_T^\pi+e^{-rT}V_T].\label{eq:mainalpha}
\end{align}
Here $V_T$ is the productive value of the firm that creditors inherit, in the information state and with the activity installed at default. The productive loss counts both owners' receipts, shareholders' before default and creditors' after it, so it charges a policy only for production that an efficient successor cannot recover. The pair $(\pi,T)$ is an \emph{equity optimum} if $q^{\pi,T}=0$, and it is \emph{efficient} if $\alpha^{\pi,T}=0$. The productive loss is never negative, because creditors can come as close to $V_T$ as they wish (condition (CC) of Assumption~\ref{ass:standing} below). If shareholders never default, $T=\infty$ and the terms at $T$ are zero. We write $z=\E[e^{-rT}]$ for the expected discount factor at the default date.

We maintain the following conditions, except in the exogenous benchmark below. Appendix~\ref{app:neutralproof} defines admissible policies. Supplement~\ref{app:scope} gives full details.

\begin{assumption}[Standing conditions]\label{ass:standing}
Conditional on initial information the local histories have a joint law on a product of Polish path spaces. Each project is nonexplosive and strong Markov for the usual augmentation of its own filtration, with Borel transition kernels, right-continuous paths with left limits, a continuous flow function $g_i$ and Borel Markov versions of its stand-alone stopping values.
\begin{enumerate}[leftmargin=2.8em]
\item[(I)] \emph{Integrability.} The running maximum of each project's cash flow, in absolute value, has a finite expected discounted value: $\displaystyle\E\int_0^\infty e^{-rt}\sum_{i=1}^N\sup_{0\le u\le t}|g_i(Z_i(u))|\,dt<\infty$.
\item[(RC)] \emph{Right-continuity.} The firm learns nothing by looking an instant ahead: what the histories reveal just after any vector of local times is what they reveal at it.
\item[(QL)] \emph{Rested projects (quasi-left-continuity).} When there is no cross-learning, every rested project has a cash flow bounded below and brings no news at a time that can be foreseen.
\item[(CC)] \emph{Continuation.} After any history and for any payment $m\ge0$, whoever continues the firm with the right to retire for $m$ can come arbitrarily close to the retirement value $W_m$ of a firm that starts in the inherited information state with the inherited installed activity, and can do no better.
\end{enumerate}
\end{assumption}

A policy is \emph{admissible} if it uses only what the firm has observed: at each date the effort shares, the switches and the decision to default depend only on the histories that the project clocks have revealed by then, and on a randomization that is independent of the projects.

Condition (CC) is the dynamic programming principle at a handover. It is a condition on the technology, not on behavior. Projects with finitely many states and finite rates, and the business and the trial of Example~\ref{sec:example}, satisfy (QL). Appendix~\ref{app:converse} verifies the conditions for the firms in Theorem~\ref{thm:converse}, including (CC) for all independent finite-state chains. Supplement~\ref{app:scope} treats the business and trial.

The second benchmark of Section~\ref{sec:neutral} needs less structure than the clock model. Opportunities are \emph{exogenous} when the cash flow $g_i(t)$ that each project $i$ would pay at date $t$, and everything the firm observes, evolve in the same way whatever the firm works on, and
\begin{equation}\label{eq:exoint}
 \E\int_0^\infty e^{-rt}\max_i|g_i(t)|\,dt<\infty .
\end{equation}
The flows may then depend on one another and on the past in any way: no Markov property or independence is required. Formally, the flows are progressive processes on a filtered probability space that satisfies the usual conditions and does not depend on the allocation of effort, and policies are progressive effort shares and stopping times of its filtration. In the clock model, idle speeds $\theta=\mathbf1$ give exogenous opportunities, and (I) implies \eqref{eq:exoint}.

\subsection{The option to default}\label{sec:option}

Equity is worth the unlevered firm, less a riskless perpetuity, plus an option to default. The value of that option is
\begin{equation}\label{eq:option}
 U_M=W_M-V=S_c-(V-M),\qquad 0\le U_M\le M .
\end{equation}
It is the value of the retirement option of Whittle (1980): what the right to stop and collect $M$ adds to the productive problem. We write $U_M(t)$ for the value of the option at date $t$: the same difference, for the firm as it stands at that date.

\begin{proposition}[The default option]\label{prop:option}
If $(\pi,T)$ is an equity optimum and $\sigma\le T$ is a date that depends only on what the firm has observed by then (a stopping time), then
\begin{equation}\label{eq:optionpath}
 \alpha^{\pi,\sigma}=\E\bigl[e^{-r\sigma}U_M(\sigma)\bigr]-U_M(0).
\end{equation}
For every admissible operating and default policy,
\begin{equation}\label{eq:optionbound}
 \alpha^{\pi,T}\le q^{\pi,T}+\E\bigl[e^{-rT}U_M(T)\bigr]-U_M(0).
\end{equation}
\end{proposition}

A policy can cost production more than it costs shareholders only by raising the discounted value of the default option between issue and handover. Along an equity optimum the production lost and the option's appreciation agree at every date: $\alpha^{\pi,\sigma}$ is the production lost if an efficient owner took over at $\sigma$, and it equals the option's expected appreciation by then. Between any two dates before default, the production lost is the option's expected appreciation. Shareholders therefore operate an inefficient project only when it makes their option to default more valuable, and what they give up equals what the option gains. Debt is neutral when no operating choice can raise the option's value. Appendix~\ref{app:neutralproof} gives the proof.

\section{Neutrality and its boundary}\label{sec:neutral}

A fixed coupon adds an option to stop paying. By Proposition~\ref{prop:option}, that option changes experimentation only if some operating choice can raise its value. Two classes of technologies rule this out (Theorem~\ref{thm:main}), and no other class does (Theorem~\ref{thm:converse}).

\Needspace{12\baselineskip}
\begin{theorem}[Debt neutrality]\label{thm:main}\label{prop:neutral}
Let switching be free. Suppose either (i) that the firm is a classical bandit and Assumption~\ref{ass:standing} holds, including its condition (QL), or (ii) that opportunities are exogenous, with arbitrary dependence among them. Then no admissible policy and default time raises the expected discounted value of the option to default:
\begin{equation}\label{eq:nodrift}
 \E\bigl[e^{-rT}U_M(T)\bigr]\le U_M(0).
\end{equation}
An equity optimum exists and
\begin{equation}\label{eq:strongmain}
                 0\le\alpha^{\pi,T}\le q^{\pi,T}
\end{equation}
for every admissible policy and default time. Every equity optimum is efficient. An equity policy within $\varepsilon$ of optimality loses at most $\varepsilon$ in productive value.
\end{theorem}

The theorem can be read from the creditors' side. At default creditors give up the remaining coupons, worth $M$, and receive a firm worth $V_T$. A policy's discounted \emph{default shortfall} is
\begin{equation}\label{eq:policy-shortfall}
 \mathcal P^{\pi,T}=\E[e^{-rT}(M-V_T)].
\end{equation}
Debt is worth the riskless perpetuity less this shortfall, and equity is worth $V-M$ plus the shortfall less the productive loss. Since optimal equity is worth $V-M+U_M(0)$ by \eqref{eq:option},
\begin{equation}\label{eq:shortfall-objective}
 \alpha^{\pi,T}-q^{\pi,T}=\mathcal P^{\pi,T}-U_M(0).
\end{equation}
An operating mistake can benefit equity only if it raises the default shortfall by more than the production it destroys. Inequality \eqref{eq:strongmain} says that none does: $\mathcal P^{\pi,T}\le U_M(0)$ for every admissible operating and default policy, with equality at an equity optimum. Shareholders bear at least the productive value a deviation destroys; they cannot extract additional value from creditors.

\subsection{The classical bandit}\label{sec:classical}

Let the firm be a classical bandit: every project is rested, the projects are independent, and switching is free. Its productive problem is a multi-armed bandit. The Gittins index of project $i$ in state $x$ is
\begin{equation}\label{eq:index}
 \Gamma_i(x)=\sup_{\tau>0}
 \frac{\E_x\int_0^\tau e^{-rt}g_i(Z_i(t))\,dt}
      {\E_x\int_0^\tau e^{-rt}\,dt},
\end{equation}
where the stopping rules use that project's own history. It is the largest constant flow against which temporary operation of the project is worthwhile. While it continues, the productive firm works only on projects with the highest current index, sharing effort among tied projects when necessary.

The retirement value in \eqref{eq:mainvalues} adds a safe project paying $c$ forever, whose index is $c$. Once this safe project becomes best, the real projects' indices do not change while they are set aside, so committing to it costs nothing. Before default, the productive and equity problems rank the real projects in the same way. For a right to retire, Whittle (1980, Theorem~1) proves this in discrete time and El Karoui and Karatzas (1997, Theorem~7.1, Remark~7.7) in continuous time, with general histories.

The same results give the option's value a product form. Let $T_i(m)$ be the first time at which it is optimal to retire project $i$ for a payment $m$ when the project is run alone, and let
\begin{equation}\label{eq:Pi}
 \Pi_m(x)=\prod_{i=1}^N\E_{x_i}\bigl[e^{-rT_i(m)}\bigr]
\end{equation}
be the product of the projects' stand-alone discount factors to retirement. Then
\begin{equation}\label{eq:mainproduct}
 U_M(x)=\int_0^M\Pi_m(x)\,dm .
\end{equation}
Work done by handover plus the wait to the next retirement opportunity can never be less than the wait to the first one. Appendix~\ref{app:rested} applies this comparison at fixed project ages and then approximates a random handover. This gives \eqref{eq:nodrift} and hence \eqref{eq:strongmain} by Proposition~\ref{prop:option}.

Debt then changes when shareholders stop, not which experiment the firm runs. Along an optimal index allocation, the earliest optimal default is the first time all real-project indices are at most $c$:
\begin{equation}\label{eq:defaulttime}
 T^*=\inf\{t\ge0:\max_i\Gamma_i(X_i(t))\le c\}.
\end{equation}
This includes immediate default. Where the highest index equals the coupon, other optimal choices can change the default date while remaining efficient.

\begin{corollary}[The price of default]\label{cor:price}
In the classical bandit, debt has the same value $B_c$ at every equity optimum,
\[
 B_c=M-U_M=\int_0^M(1-\Pi_m)\,dm .
\]
If shareholders follow the index allocation and default at $T^*$, then $\E\bigl[e^{-rT^*}\bigr]=\Pi_M$.
\end{corollary}

Under the index allocation with default at $T^*$, the price of a dollar paid at default is the product of the projects' stand-alone prices: default comes when each project has reached its own retirement point, and the project clocks add up to calendar time. At every equity optimum, debt is worth the riskless perpetuity less the option to default, by \eqref{eq:shortfall-objective} and Theorem~\ref{thm:main}, and, when $B_c>0$, the credit spread is $c/B_c-r$. Appendix~\ref{app:neutralproof} gives the proof. A tax on shareholders' receipts net of the coupon, with full loss offsets, and a proportional loss of value at default leave shareholders' optimal policies unchanged, so the experiments they run remain efficient; Supplement~\ref{app:leverage} proves this, prices debt with both frictions, and gives the first-order condition that an optimal coupon satisfies.

\paragraph*{A business and a trial.} Let both projects of Example~\ref{sec:example} be rested. The trial's index is
\[
 \Gamma_E(p)=\frac{ra+\lambda p b}{r+\lambda p}
\]
before success and $b$ afterward. The business's index is proportional to its cash flow, $\Gamma_X(x)=\chi x$, where
\begin{equation}\label{eq:chi}
 \chi=\frac{\xi}{\xi-1},\qquad
 \tfrac12\sigma^2\xi(\xi-1)+\mu\xi-r=0,\qquad\xi>1.
\end{equation}
The multiple $\chi$ exceeds one and rises with volatility: a volatile business is worth keeping at a cash flow below the coupon. Shareholders default on the business alone when its cash flow falls to $c/\chi$, as in Leland (1994), and on the trial alone when its index falls to the coupon. If $a<c<\Gamma_E(1)$, this happens when the belief falls to
\[
 p^*(c)=\frac{r(c-a)}{\lambda(b-c)},
\]
which then lies in $(0,1)$; if $c\le a$ shareholders never default on a trial with $p>0$ before a success, and if $c\ge\Gamma_E(1)$ they default at once.

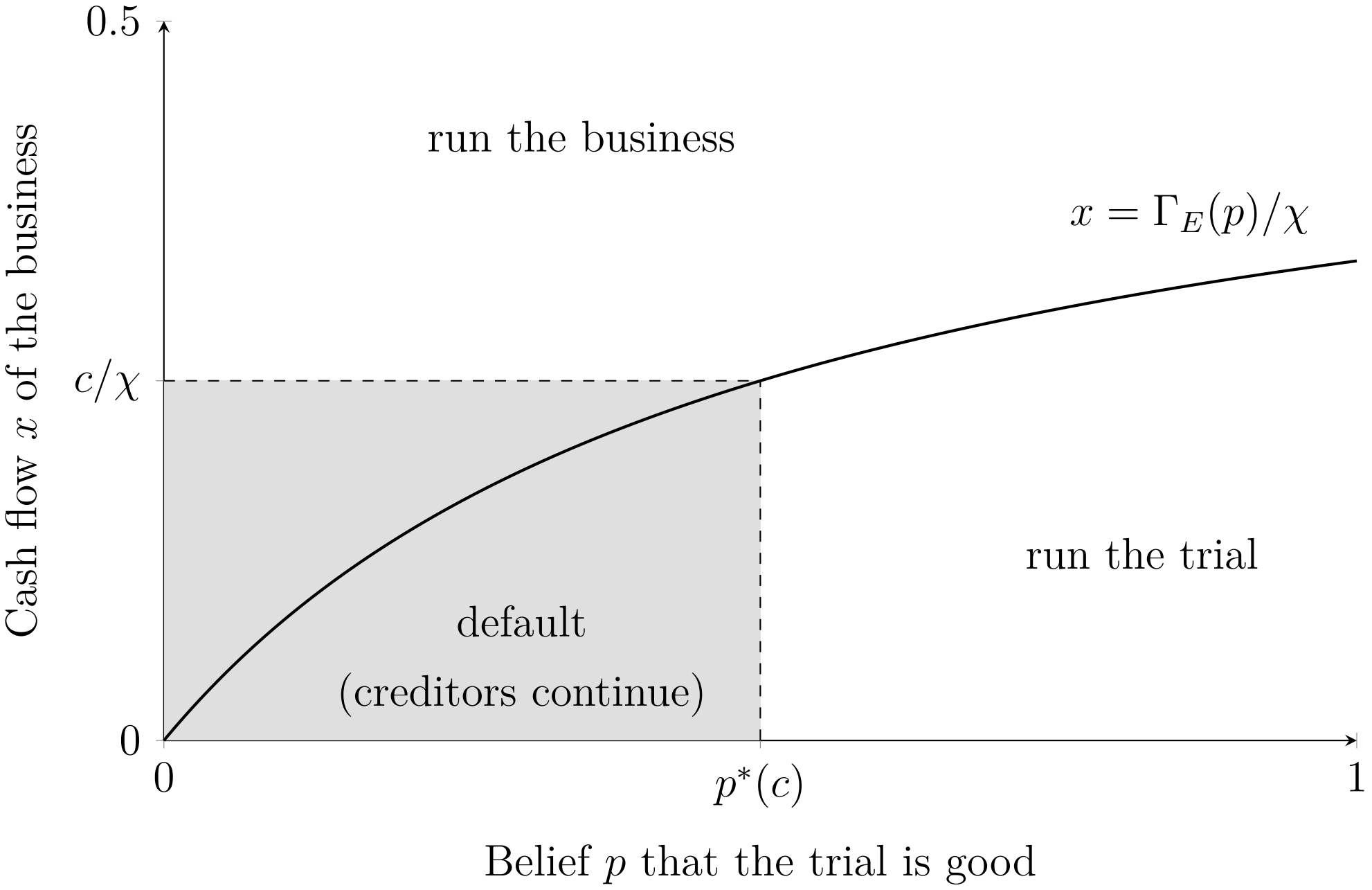
\begin{figure}[t]
\centering
\begin{tikzpicture}
\begin{axis}[width=0.86\textwidth,height=0.56\textwidth,
 xlabel={Belief $p$ that the trial is good},
 ylabel={Cash flow $x$ of the business},
 xmin=0,xmax=1,ymin=0,ymax=0.5,
 axis lines=left,
 xtick={0,1}, extra x ticks={0.5}, extra x tick labels={$p^*(c)$},
 ytick={0,0.5}, extra y ticks={0.25}, extra y tick labels={$c/\chi$},
 tick label style={font=\normalsize}, label style={font=\normalsize}, clip=false]
\addplot[fill=gray!25,draw=none] coordinates {(0,0) (0.5,0) (0.5,0.25) (0,0.25)} \closedcycle;
\addplot[domain=0:1,samples=200,thick,black] {x/(1+2*x)};
\addplot[dashed,black] coordinates {(0.5,0) (0.5,0.25)};
\addplot[dashed,black] coordinates {(0,0.25) (0.5,0.25)};
\node[font=\normalsize] at (axis cs:0.35,0.42) {run the business};
\node[font=\normalsize] at (axis cs:0.82,0.13) {run the trial};
\node[font=\normalsize,align=center] at (axis cs:0.3,0.055) {default\\(creditors continue)};
\node[font=\normalsize,anchor=south] at (axis cs:0.86,0.34) {$x=\Gamma_E(p)/\chi$};
\end{axis}
\end{tikzpicture}
\caption{A rested business and a rested trial. The productive firm works on the business above the curve $x=\Gamma_E(p)/\chi$ and on the trial below it. Before a success, under a consol with coupon $c$, shareholders do the same except in the shaded rectangle $x\le c/\chi$, $p\le p^*(c)$, where no index exceeds the coupon and they default; creditors then continue with the productive policy from the state reached. Business with $\mu=0$, $\sigma=0.2$ and $r=0.04$, so that $\chi=2$; trial with $a=0$, $b=1$, $\lambda=0.08$; coupon $c=0.5$.}
\label{fig:policy}
\end{figure}

Together, the firm works on the business when $\chi x>\Gamma_E(p)$ and on the trial otherwise, with or without debt, and shareholders default when both projects are at or below their own default points (Figure~\ref{fig:policy}). The firm need not exhaust every project before default, and default is not abandonment: creditors continue with the same projects. Debt can be risky although no production is lost. Starting from $(x,p)=(1/10,2/3)$ in the figure, the trial is initially worth running but reaches the default boundary without success with probability $2/3$. There the belief has fallen to $1/2$, shareholders default, and creditors keep running the same trial: its index, $1/2$, still exceeds the business's, $1/5$.

\subsection{Exogenous opportunities}

The second technology is the reversible-investment benchmark of Manso (2008). If all opportunities and information evolve independently of the operating choice, current operation does not change what the firm can do or know later. With free switching, a continuing owner chooses the highest current flow. Both owners face the same comparison because subtracting the common coupon from every flow does not change the ranking of the flows.

Default still involves an optimal stopping decision. Hypothesis~(ii) of Theorem~\ref{thm:main} allows opportunities that depend on one another and on the past in any way: it asks only that what the firm observes not depend on what it operates and that discounted flows be integrable, as in \eqref{eq:exoint}. In the clock model, $\theta=\mathbf1$ gives this environment: every history runs and is observed on calendar time. In place of an index, the proof uses the value of collecting the largest available flow until an optimally chosen date. Shareholders' problem and the productive problem are two such values for the same exogenous flow, one when stopping pays $M$ and one when stopping pays nothing. The option's value is their difference, so no operating choice moves it.

With rested projects, creditors inherit the consequences of pre-default learning. With exogenous opportunities, the firm observes the same history under any operating choice. The two technologies are the two ends of the clock model, and debt is neutral at both.

\subsection{No other neutral class of technologies}\label{sec:boundary}

The product formula uses three properties: switching is free, an idle project stands still, and news about one project does not change beliefs about another. Neutrality needs all three, unless every opportunity evolves regardless of use.

A class of technologies fixes the switching fees and the idle speeds, and allows or excludes cross-learning. Let $\mathcal C_{\rm ind}(\theta)$ be the class of all technologies of Section~\ref{sec:model} that have idle speeds $\theta$ and no cross-learning and satisfy Assumption~\ref{ass:standing}, and let $\mathcal C_{\rm dep}(\theta)$ be the larger class that allows arbitrary dependence of local histories. Independence is conditional on initially observed information.

\begin{theorem}[No other neutral class of technologies]\label{thm:converse}
Fix $N\ge2$, $r>0$, a finite nonnegative switching-cost matrix $K$ with effective fees $d$ from \eqref{eq:effective}, and idle speeds $\theta\in[0,1]^N$. Say that debt is \emph{neutral in a class} if an equity optimum exists and every equity optimum is efficient, for every technology in the class and every coupon, initial information state and installed activity. In each class, debt is neutral if and only if switching is free and:
\begin{enumerate}
\item[(i)] in the class without cross-learning, $\mathcal C_{\rm ind}(\theta)$, either every idle project stands still, $\theta=\mathbf0$, or every project runs on calendar time, $\theta=\mathbf1$;
\item[(ii)] in the class with arbitrary dependence, $\mathcal C_{\rm dep}(\theta)$, every project runs on calendar time, $\theta=\mathbf1$.
\end{enumerate}
When the condition fails, the class contains a firm with finitely many states and bounded cash flows that has positive initial equity, risky debt and default probability one half, and in which every equity optimum loses production, so both statements remain true if neutrality asks only that some efficient equity optimum exist. By Proposition~\ref{prop:option}, each such optimum raises the expected discounted value of the option to default.
\end{theorem}

Sufficiency is Theorem~\ref{thm:main}. For necessity, Appendix~\ref{app:converse} constructs a firm with a strict loss for each excluded case: each positive effective fee, each vector of idle speeds other than $\mathbf0$ and $\mathbf1$, and, with dependence, each vector of idle speeds other than $\mathbf1$.

Three small firms in Supplement~\ref{app:three-firms} show the mechanisms, one for each way the product formula fails. \emph{A return fee.} Entering a trial is free and returning to a safe business is costly. The productive firm keeps the business. Shareholders enter the trial and default if it fails, leaving creditors a firm that must pay the fee to return to the business. \emph{An idle project that changes.} A business may crash at any moment, whether or not the firm works on it, and a pilot resolves faster when worked than when idle. The productive firm runs the business first and keeps the untested pilot for after the crash. Shareholders run the pilot first: a failed pilot and a crashed business end the firm, and bringing that end forward saves them coupons. \emph{Shared news.} Two rested projects share one quality, which the first report reveals. Shareholders default after bad news whichever project reports it, so they do not care what a failure leaves behind. They start with the slow project, whose failure leaves creditors the less valuable unfinished project, whereas the productive firm starts with the fast one.

\section{How much production is lost}\label{sec:bounds}

Two frictions take a firm away from the classical bandit: switching costs, and idle projects that change. This section bounds the production that debt destroys under each. Each bound limits how far the friction lets operating choices raise the value of the option to default. Table~\ref{tab:sizes} collects the bounds, with the benchmarks of Section~\ref{sec:neutral} and the bound for a bond that matures, from Section~\ref{sec:maturity}. In the rows for a consol, $T$ is shareholders' default date and $z=\E[e^{-rT}]$.

\begin{table}[htbp]
\centering
\caption{Productive loss at an equity optimum}\label{tab:sizes}
\normalsize
\begin{tabular}{@{}>{\raggedright\arraybackslash}p{0.25\textwidth}>{\raggedright\arraybackslash}p{0.31\textwidth}>{\raggedright\arraybackslash}p{\dimexpr0.44\textwidth-4\tabcolsep\relax}@{}}\toprule
Firm and result & Loss at most & Conditions\\\midrule
Classical bandit, or exogenous opportunities\par\emph{Theorem~\ref{thm:main}} & $0$ & Free switching\\\addlinespace
Switching fees\par\emph{Theorem~\ref{thm:fees}} & $N\bar d\,z$ & Independent rested projects, $N=2$ or additive exit and entry fees\\\addlinespace
Idle projects that change or share news\par\emph{Proposition~\ref{prop:idle}} & $3(\eta+\kappa)\,\bar g/r$ & Free switching; flows in $[0,\bar g]$; $\kappa=0$ for independent projects, $\eta=0$ for rested ones\\\addlinespace
Classical bandit, bond with face $P$ due at $H$\par\emph{Proposition~\ref{prop:debt-maturity}(b)} & \begin{tabular}[t]{@{}l@{}}$\min\{d_H\max\{P,c/r\},$\\$\phantom{\min\{}(1-d_H)V\}$\end{tabular} & Free switching; nonnegative flows\\\bottomrule
\end{tabular}

\smallskip
\parbox{0.95\textwidth}{\normalsize Debt is a consol with coupon $c$ except in the last row. Here $\bar d$ is the largest switching fee, $\bar g$ the largest cash flow, $\eta$ the largest total speed of the idle projects, $\kappa$ the distance of the projects from independence, $z$ the expected discount factor at shareholders' default date, $d_H$ the price at issue of a dollar paid at maturity, and $V$ the productive value. Conditions are abbreviated; each result states them in full, with Assumption~\ref{ass:standing}.}
\end{table}

\subsection{Switching fees}\label{sec:fees}

A fee does not change how projects evolve, so no order of work raises the value of the fee-free option to default. What shareholders can change is what creditors must pay to put the firm back on a productive path.

Let projects be independent and rested, with effective fees $d$ from \eqref{eq:effective} and largest fee $\bar d$. The installed activity is now part of the state. Fees do not lower the value of the option to default, and at an equity optimum the loss is at most the productive value that fees destroy for the creditors who take over, discounted from default (Lemma~\ref{lem:fees} in Supplement~\ref{app:fee-finite}).

With two projects, the loss is at most the cost of one round trip, discounted from default. Any fees can be charged on entry by setting $e_1=d(2,1)$ and $e_2=d(1,2)$ and both exit fees to zero.

\begin{theorem}[Switching fees]\label{thm:fees}\label{prop:fees}
Let projects be independent and rested under Assumption~\ref{ass:standing}. Suppose $N=2$ or switching from $i$ to $j$ costs $d(i,j)=o_i+e_j$ for $i\ne j$, with $o_i,e_j\ge0$. Every equity optimum loses at most $z\sum_j\max_i d(i,j)\le N\bar d\,z$. The coefficient $N$ is sharp.
\end{theorem}

Lemma~\ref{lem:exampleCC} in Supplement~\ref{app:scope} verifies the continuation condition for a business as in Leland (1994) and a trial. Neither fee alone bounds the loss: by Theorem~\ref{thm:converse}, some two-project firm loses when one fee is positive and the other is zero. In Appendix~\ref{app:fees}, shareholders leave each of $N-1$ projects while it still pays the coupon and default on the last. Creditors revisit the $N-1$ unfinished projects and return to the last. The loss approaches the cost of these $N$ moves, discounted from default. With arbitrary fees and finitely many states, the loss is at most $\bar d(1+\nu/r)z$, where $\nu$ bounds the transition rates (Supplement~\ref{app:fee-finite}).

Banks and Sundaram (1994) show that switching costs can rule out a project-by-project index policy. Creditors can instead follow a productive plan using the histories already observed. When a visit requires new work, they extend it until the project would retire on its own in an auxiliary problem. The bound allows for the exit fee on the project installed at default and a first visit to each project. The surplus from the extra work and the savings from optimizing before default cover repeat visits in expectation.

\subsection{Idle projects that change}\label{sec:idle}

An idle project can change in two ways. It can move on its own: a business deteriorates, a patent runs down, a trial keeps reporting. Or the firm can learn about it from another project, as when two drugs share a mechanism. In both cases the order of work can move the value of the option to default, and the loss is bounded by how much idle projects change.

Let switching be free, and let each project have cash flows in $[0,\bar g]$. Idle project $i$ runs at speed $\theta_i$, and
\[
 \eta=\sum_i\theta_i-\min_i\theta_i
\]
is the largest total speed of the idle projects: the firm always works on some project, and the idle ones are fastest in total when it works on the project with the lowest idle speed. To measure shared news, compare the firm with the firm in which each project behaves in the same way on its own but the projects are independent. The \emph{distance from independence} $\kappa\in[0,1]$ is the largest difference, over all events about the projects' histories, between the probabilities that the two firms give to an event: the total-variation distance between the joint law of the histories and the product of its marginals. It is zero when the projects are independent.

\begin{proposition}[Idle projects that change]\label{prop:idle}
Let switching be free. Each project earns a flow in $[0,\bar g]$ and brings no news at a foreseeable time, as in (QL). Impose Assumption~\ref{ass:standing} both on the firm and on its counterpart with the same marginal laws and independent projects. Both firms use the same admissible rules on observed histories and independent randomization, allowing nearly optimal creditor continuations to be appended measurably.
Every policy and default time lose at most $3(\eta+\kappa)\,\bar g/r$ more production than they cost shareholders:
\[
 \alpha^{\pi,T}\le q^{\pi,T}+3(\eta+\kappa)\,\bar g/r.
\]
In particular, every equity optimum loses at most $3(\eta+\kappa)\,\bar g/r$. With independent projects $\kappa=0$, and with rested projects $\eta=0$. If $c>\bar g$, shareholders default at once and nothing is lost.
\end{proposition}

Given $\eta$ and $\kappa$, the bound does not depend on the number of projects, on the number of states, or on how fast news arrives while a project is worked on. With independent projects, compare the firm with the classical bandit that has the same projects. The firm's project clocks together advance at a rate between $1$ and $1+\eta$. Appendix~\ref{app:idle} compares three values on these clocks, the productive value at the start, shareholders' value and what creditors recover, and accounts for the additional expected appreciation of the rested option from discounting on calendar time. With rested projects, compare the firm with the one in which the projects have the same individual laws and are independent. Debt is neutral in that firm, as in Theorem~\ref{thm:main}, whatever the projects' state spaces. A plan earns the same in the two firms unless the histories it meets differ, which has probability at most $\kappa$, and then, for $c\le\bar g$, at most $\bar g/r$ is at stake; again three values enter. For a fixed rule, raising the coupon above $\bar g$ only adds to the equity shortfall and leaves the productive loss unchanged. With both frictions, the two comparisons combine.

Appendix~\ref{app:idle} allows idle speeds to depend on the active project and sharpens the bound using only the histories the firm can observe.

The linear order cannot be improved in either argument. A firm with idle speed $t$ loses $t/[128(1+t)]$, and a firm whose two projects have qualities with correlation $\rho$ loses $\rho/192$ (Supplement~\ref{app:idle-more}). The two frictions can reinforce each other: one firm loses $1/2160$ with idle speed $1/9$ alone, $1/540$ with a common quality alone, and $1/216$ with both.

\section{Debt schedules}\label{sec:maturity}

A consol rewards default with the same amount at every date: the coupons it avoids. A bond that matures does not. Let a coupon $c\ge0$ be due until default or maturity $H$, which is either a fixed date $0<H<\infty$ or an exponential time with rate $\psi>0$, independent of everything else and not announced in advance. At maturity shareholders either pay the face $P\ge0$ and own the firm outright, for $V_H-P$, or surrender it for nothing, so they receive $(V_H-P)^+$. Either way the firm is then run efficiently. For a policy $\pi$ and default time $\tau$, shareholders' control ends at $T=\min\{\tau,H\}$, and their value is
\[
 \E\Bigl[R_T^\pi-\frac cr\bigl(1-e^{-rT}\bigr)+e^{-rH}\one_{\{\tau\ge H\}}(V_H-P)^+\Bigr].
\]
What the policy costs shareholders is the amount by which this falls short of its supremum over policies and default times, and its productive loss $\alpha^{\pi,T}$ is defined by \eqref{eq:mainalpha}. Write $d_H=\E\bigl[e^{-rH}\bigr]$ for the price at issue of a dollar paid at maturity. More generally, a debt schedule sets in advance a bounded nonnegative coupon rate and fixed principal payments, due at finitely many fixed dates strictly after issue or at an independent exponential date; shareholders pay each or surrender, as at maturity. A schedule is \emph{neutral from issue} in a firm if, at issue, an equity optimum exists and every equity optimum is efficient.

\begin{proposition}[Debt schedules]\label{prop:debt-maturity}
\begin{enumerate}
\item[(a)] Only consols are neutral from issue in every classical bandit: for any other debt schedule some such firm has an equity optimum, and every equity optimum loses production.
\item[(b)] In a classical bandit with nonnegative cash flows, every equity optimum of the bond loses at most $\min\{d_H\max\{P,c/r\},\,(1-d_H)V\}$.
\end{enumerate}
\end{proposition}

Part~(a) shows that the consol is the only debt schedule neutral from issue across classical bandits: under any other schedule, what shareholders avoid by surrendering changes over time, and the order of experiments can raise the value of their options. A bond that matures gives shareholders a second option, at maturity: with a positive face they hold a call on the firm struck at the face, and with zero face the coupons stop at maturity. In one firm that shows the converse, shareholders keep a business when the productive firm would try an upgrade, because creditors would share in the gain from success; in another, they work the longer-lived of two expiring businesses first, to keep the option of surrendering the shorter-lived one. Tying repayment to the firm's value does not help. Two operating plans can produce the same value but leave the firm worth different amounts at maturity, and shareholders prefer the plan that leaves creditors less: if creditors receive at maturity any amount between zero and $V_H$ that depends only on $V_H$, neutrality in every classical bandit requires $c=0$ and a repayment of zero (Appendix~\ref{app:maturity}).

Part~(b) compares a single bond with a consol. Changing the order of work can improve the settlement relative to the consol by at most $\max\{P,c/r\}$ discounted from maturity. With nonnegative flows, crediting work already done toward the productive plan also bounds the loss by $(1-d_H)V$. Thus the loss vanishes at both extremes of maturity (Appendix~\ref{app:maturity}).

What if shareholders must refinance on the same terms to retain control? As in He and Xiong (2012), they cover the gap between face and new proceeds. In a classical bandit, every stationary Markov equilibrium loses at most $d_H\max\{P,c/r\}/(1-d_H)$. Each lender pays before shareholders choose the experiment that affects its recovery. Supplement~\ref{app:refinancing} gives an example in which rolling over arbitrarily short zero-coupon loans destroys nearly one percent of productive value, while a consol raises the same amount without loss.

\section{Conclusion}\label{sec:conclusion}

Debt gives shareholders an option to default, and they give up production only to make that option more valuable. In a classical bandit, or with free switching among opportunities that evolve and are observed regardless of use, no operating choice can do so: a perpetual coupon changes when shareholders stop and nothing else. Among classes of technologies described by their switching fees, the speeds of their idle projects and the dependence among their projects, these are the only two of which this is true. Every debt schedule other than the consol changes which experiment some classical bandit runs. The same neutrality makes the classical bandit a tractable model of capital structure: debt prices and the first-order condition for an optimal coupon follow from the projects' stand-alone discount factors (Corollary~\ref{cor:price} and Supplement~\ref{app:leverage}).

Each friction limits how far the order of work can raise the option value. With independent rested projects, the loss is at most the discounted cost of one round trip for two projects. For $N$ projects with exit and entry costs, the sharp bound is $N$ times the largest fee, discounted from default. With free switching and bounded nonnegative flows it is at most three times the largest capitalized flow times the sum of the maximum total idle speed and the distance from independence. In a classical bandit with nonnegative flows the loss at an equity optimum under a single bond vanishes as maturity lengthens.

\appendix
\numberwithin{proposition}{section}
\numberwithin{theorem}{section}
\numberwithin{corollary}{section}
\numberwithin{lemma}{section}

\section{Proofs of Proposition~\ref{prop:option}, Theorem~\ref{thm:main} and Corollary~\ref{cor:price}}\label{app:neutralproof}

\paragraph*{Policies and information.}
Condition on initial information. Let $\F_i(u)$ reveal project $i$ through age $u$, and $\F(s)$ all histories through ages $s=(s_i)_i$ and an independent seed, with common completion. Condition (RC) requires $\F(s)=\bigcap_n\F(s+n^{-1}\one)$ and (QL) requires, for each independent rested project, $\inf g_i>-\infty$ and $\F_i(\tau-)=\F_i(\tau)$ at every predictable time $\tau$.
A finite vector $C\ge0$ is a \emph{stopping point} if $\{C\le s\}\in\F(s)$ for all $s$, with inequalities coordinatewise. Then $B\in\F(C)$ if $B\cap\{C\le s\}\in\F(s)$ for all $s$. Each $A(t)$ must be a stopping point. Efforts are progressive for $\G_t=\F(A(t))$, switches and default occur at stopping times and destinations are known at the switch. Clocks extend beyond default.

\begin{lemma}[Stopping and restarting]\label{lem:handover}
For finite stopping points $C,D$, $B\in\F(D)$ implies $B\cap\{D\le C\}\in\F(C)$. At any finite stopping time $U$, $A(U)$ is a stopping point and $\G_U\subseteq\F(A(U))$, with equality for rested clocks. For independent projects, conditional on $\F(C)$ the residual paths are independent with laws started at $Z_i(C_i)$.
\end{lemma}
\begin{proof}
Round $C$ up to dyadic corners $C_n\downarrow C$. Partitioning on $C_n$ gives the first claim there. For $B'\in\bigcap_n\F(C_n)$, intersect $\{C\le s\}$ with $\bigcup_n(B'\cap\{C_n\le s+\varepsilon\one\})$ and use (RC). Thus the intersection of the fields is $\F(C)$ and the claim passes to the limit. For $B\in\G_U$, $B\cap\{A(U)<v\}$ is the union over rational $q\ge0$ of $B\cap\{U\le q,A(q)<v\}$ in $\F(v)$, with strict inequalities coordinatewise. Use (RC) for weak inequalities and take $B=\Omega$ for the stopping point. For rested clocks, $\{U\le t\}=\{A(U)\le A(t)\}$ gives the converse inclusion by the first claim.

Enlarge the completed local field of $i$ by all other paths and the seed, calling it $\mathcal K^i_u$. For $B\in\F(C)$, $B\cap\{C_i\le u\}\in\mathcal K^i_u$ by bounding all other ages by $n$ and taking the union. Thus $C_i$ is a stopping time and $\F(C)\subseteq\mathcal K^i_{C_i}$. The ages and current states are known at $C$ by upper rounding and right-continuity. Independence preserves strong Markov in the enlargement by conditioning on the added variables (take sections at rational times, then use right-continuity). In a product of bounded residual tests replace one factor at a time by its Markov expectation, since all other residuals are known in $\mathcal K^i_{C_i}$. A monotone class argument gives the joint law.
\end{proof}

\paragraph*{Accounting.}
At a stopping time $\sigma$ write $W_m(\sigma)$ for the measurable value at the inherited record, including beliefs and installed activity. For $m\ge0$, (CC) requires
\[
 \sup_{\pi',\,\tau\ge\sigma}\E[R_\tau^{\pi'}+e^{-r\tau}m]=\E[R_\sigma^\pi+e^{-r\sigma}W_m(\sigma)]
\]
over admissible extensions agreeing through $\sigma$. A new switch at $\sigma$ is charged to the extension. Thus
\[
 H_m(\sigma)=W_m-\E[R_\sigma^\pi+e^{-r\sigma}W_m(\sigma)]\ge0
\]
is the loss from fixing the policy through $\sigma$ and optimizing thereafter. In particular, $H_0(\sigma)=\alpha^{\pi,\sigma}$ and $H_M(\sigma)\le q^{\pi,T}$ whenever $\sigma\le T$, since the firm can follow $\pi$ to $T$ and retire. Subtracting gives
\[
 \alpha^{\pi,\sigma}=H_M(\sigma)+\E[e^{-r\sigma}U_M(\sigma)]-U_M(0).
\]
This proves Proposition~\ref{prop:option} by taking $\sigma=T$ or $q^{\pi,T}=0$. For Theorem~\ref{thm:main} it remains to establish existence and \eqref{eq:nodrift}. In the exogenous case we verify the continuation argument below.

\subsection{Stopping and exogenous opportunities}\label{app:sampling}\label{sec:exoproof}

For a progressive flow $h$ on a usual filtration with $\E\int_0^\infty e^{-rt}|h_t|\,dt<\infty$, put $R_t=\int_0^t e^{-ru}h_u\,du$. Let $J^m$ be the Snell envelope of $R_t+e^{-rt}m$, including $R_\infty$ at infinity. The reward is continuous and dominated by an integrable variable. Hence $J^m$ is a right-continuous class-$D$ supermartingale and, from any stopping time, a martingale until first contact, which is optimal.

For exogenous opportunities take $h_t=\max_i g_i(t)$, using \eqref{eq:exoint}. The lowest maximizing label is progressive. Choosing it after $\sigma$ until first contact attains the conditional continuation value $e^{-r\sigma}W_m(\sigma)=J_\sigma^m-R_\sigma$, since operation affects neither the flows nor the filtration. Thus the accounting above applies, with $W_m=\E J_0^m$ and $U_M(0)=\E[J_0^M-J_0^0]$ for random initial information. Starting at zero gives an optimum.

The discounted option $D_t=J_t^M-J_t^0$ lies in $[0,Me^{-rt}]$ by comparison at every stopping rule. From date zero until first contact $\tau$ of $J^0$, $D$ is a supermartingale. At contact $D_\tau=Me^{-r\tau}$ by the obstacle for $J^M$, so $D_T\le D_{T\wedge\tau}$. Optional sampling gives \eqref{eq:nodrift}. The same comparison from any date with payments $m+\delta$ and $m$ makes $J^{m+\delta}-J^m$ a supermartingale.

\subsection{The classical bandit}\label{app:rested}

For project $i$ alone let $w_i(y;m)$ be its retirement value. Its first contact $T_i(m)$ is the first visit to $\{y:w_i(y;m)=m\}$. Indeed, with $h_t=g_i(Z_i(t))$, the Borel Markov version gives $J_t^m=R_t+e^{-rt}w_i(Z_i(t);m)$ at every stopping time, hence indistinguishably by the optional section theorem.

Independence gives condition (F.4) of El Karoui and Karatzas (1997). Under (I) and (QL), their Theorem~7.1, Remark~7.7 and (7.3) give an optimal index allocation retiring at $\sum_i T_i(m)$. Adding $k$ to flows and $k/r$ to retirement makes flows positive for large $k$ and shifts every payoff by $k/r$ without changing contacts. Randomization cannot improve the value. Fixing the seed preserves admissibility for almost every draw by Fubini at rational dates and corners, then continuity of clocks and (RC).

\begin{lemma}[First contacts and handover]\label{lem:path}
For independent rested projects with free switching under (I), (RC) and (QL), write $|s|=\sum_i s_i$. At every bounded stopping point $C$,
\[
 \E[e^{-r|C|}U_M(Z(C))]\le U_M(x),\qquad Z(C)=(Z_i(C_i))_i .
\]
\end{lemma}
\begin{proof}
At deterministic ages $s$ retain the histories through $s$ under the original law. Let $\sigma_i(s_i,m)$ be the first contact age of project $i$ from $s_i$ onward, including $s_i$ itself. Subtracting the conditional values in (7.30) of El Karoui and Karatzas for retirement at $M$ and at zero, undoing the common shift, gives
\[
 e^{-r|s|}U_M(Z(s))=\E\!\left[\int_0^M e^{-r\sum_i\sigma_i(s_i,m)}\,dm\,\middle|\,\F(s)\right].
\]
At $s=0$ this gives \eqref{eq:mainproduct} by independence. On a dyadic grid of mesh $h$ round $C$ up to $D=(h\lceil C_i/h\rceil)_i$. Multiply by $\one_{\{D=s\}}$, known in $\F(s)$, and sum over corners. Since $\sigma_i(s_i,m)\ge T_i(m)$, taking expectations proves the bound at $D$.

We justify the state notation and pass to $C$ without assuming (QL) under a new starting law. After any bounded stopping point, plans working one project per step of length $h$ approximate both values. Truncate the horizon by (I). Before simulating each interval of length $h$, advance each project in whole steps until its lead over its simulated age first reaches or exceeds $h$. Lemma~\ref{lem:handover} then reveals that interval, including any retirement. Every new corner $B$ is known at the current corner $A$ and dominates it, so $\{B\le s\}=\{B\le s\}\cap\{A\le s\}\in\F(s)$. At simulated date $kh$ each lead is below $2h$, so the physical date lies in $[kh,kh+2Nh]$. Thus the two clock vectors differ coordinatewise by at most $(2N+1)h$ at any common date. Continuity of the local flow primitives and integration by parts give convergence of receipts, in mean by (I). On each finite grid, Lemma~\ref{lem:handover} and backward induction over finitely many actions give measurable optimal choices and values depending only on current states. The supremum over finite horizons and dyadic meshes gives the conditional value as a function of the states, since the approximation applies on every event known at the cut.

From $C$ advance to $D$ in fixed order and follow a nearly optimal productive plan. Conversely, from $D$ replay a nearly optimal retirement plan on the $h$-grid starting at $C$. The record at $C$ is known since $\F(C)\subseteq\F(D)$. Shorten the first step on each $i$ by $D_i-C_i$, using the recorded history for that part. All later steps on that project have length $h$, so each simulated endpoint is observable. Discounting to issue gives
\[
 \begin{aligned}
 \E[e^{-r|C|}V(Z(C))]&\ge\E[e^{-r|D|}V(Z(D))]-o(1),\\
 \E[e^{-r|C|}W_M(Z(C))]&\le\E[e^{-r|D|}W_M(Z(D))]+o(1).
 \end{aligned}
\]
Indeed at most $Nh$ of work is added or skipped and all other dates shift by at most $Nh$. For $|C|\le L$ and a fixed horizon $H$, the expected cost of these timing changes is $O(h)$ since $\E\sum_i\sup_{u\le L+H+2N}|g_i(Z_i(u))|<\infty$ by (I). Let $h\downarrow0$ and then $H\uparrow\infty$, using (I) for the tails. Subtracting proves the claim.
\end{proof}

Take $C=A(T\wedge n)$ by Lemma~\ref{lem:handover}. Since $|C|=T\wedge n$ and $0\le U_M\le M$, bounded convergence gives \eqref{eq:nodrift}. Thus $0\le\alpha\le q$ in both cases.

Finally $T^*=\sum_iT_i(M)$ gives $\E[e^{-rT^*}]=\Pi_M$. At every optimum $\alpha=q=0$, so \eqref{eq:shortfall-objective} gives shortfall $U_M$ and debt value $M-U_M$, proving Corollary~\ref{cor:price}.

\section{The boundary of neutrality}\label{app:converse}

We construct strict losses for every excluded case, so even the weaker requirement of one efficient equity optimum fails.

\subsection{Verification in finite states}\label{sec:witnessCC}

\begin{lemma}[Extension after a stopping history]\label{lem:extension}
Under (RC), after any stopping time $\sigma$ one may append a feasible finite cascade with integrable discounted cost and hold a label $k$ forever, both chosen at $\sigma$. This preserves the prefix and the stopping time. The new clocks are $\overline A(t)=A(t\wedge\sigma)+(t-\sigma)^+\nu(k)$ with $\nu_i(k)=\theta_i+(1-\theta_i)\one_{\{i=k\}}$.
\end{lemma}

Call a firm a \emph{finite controlled Markov firm} if the observed state is finite and under every admissible allocation the transition counts have compensators given by rates $\sum_k a_k Q^k(x,y)$ in state $x$, for fixed generators $Q^k$.

\begin{lemma}[Continuation in finite-state firms]\label{lem:witnessCC}
(a) Independent finite-state chains at any idle speeds are finite controlled Markov firms. So are two projects that move from pending to good or bad at independent exponential local ages, possibly alongside constant projects. The ages are independent of the two qualities, which may be correlated.

(b) Every finite controlled Markov firm with finite fees satisfies (CC) at every retirement payment. At the cut and each state change an optimal continuation retires or switches by a shortest route and holds one label until the next change. This also holds with any subset of operating labels allowed after the cut and all labels available for transit.
\end{lemma}
\begin{proof}[Proof of Lemmas~\ref{lem:extension}, \ref{lem:witnessCC} and \ref{lem:posterior}]
By Lemma~\ref{lem:handover}, $C=A(t\wedge\sigma)$ reveals whether $\sigma\le t$ and, if so, the instructions. The new clocks are $\F(C)$-measurable and dominate $C$, so their lower rectangles at $s$ belong to $\F(s)$, preserving the stopped information.

For finite chains and reports, added segments are constant except on events of vanishing probability. Thus events in the intersection in (RC) are limits in probability of events in the completed field at the original corner. For reports, revealing all qualities initially preserves (RC) by the same argument and makes the chains conditionally independent. Local compensated transition counts stopped at bounded ages and jump counts, and products across distinct projects, are conditional expectations of their terminal values at deterministic corners. This persists at $A(t)$ by upper rounding, right-continuity and reverse martingale convergence as in Lemma~\ref{lem:handover}. Thus the compensated counts are calendar martingales, with rates multiplied by clock speeds (predictable by left differences almost everywhere). Integration by parts makes the sum of simultaneous jump products a nonnegative local martingale starting at zero. Hence jumps never coincide. Remove the stops by localization and bounded rates. In the original fields only reported marks affect the posterior at deterministic corners, hence also at $A(t)$ by the same rounding. Projecting marked rates back uses the left posterior, giving Lemma~\ref{lem:posterior}. Restricting counts to each pre-jump joint state gives the joint rates, linear in effort.

For allowed labels $J$ and $\Lambda>0$ bounding exit rates, put
\[
 H_jw=\frac{g_j+\Lambda w_j+Q^jw_j}{r+\Lambda},\qquad
 (\mathcal T w)_k=\max\{m,\max_{j\in J}[H_jw-d(k,j)]\}.
\]
Retire if $J$ is empty. Otherwise $\mathcal T$ contracts by $\Lambda/(r+\Lambda)$ since $I+Q^j/\Lambda$ is stochastic. Its fixed point satisfies the switching inequalities by the triangle inequality and $w_j\ge H_jw$ for allowed $j$, covering mixtures since $w$ is constant on free classes. Above $m$ a maximizing $j$ gives $w_k=H_jw-d(k,j)\le w_j-d(k,j)\le w_k$. Switch to $j$ and operate until the next jump, retiring at contact. Holding the last label after $n$ jumps gives admissible truncations by Lemma~\ref{lem:extension}. They agree until jump $n$, reached by $t$ with probability at most $\Lambda t/n$, so the limiting clocks are stopping points. Expected discounted fees from the cut are at most $\bar d(1+\Lambda/r)$ in cut units. Discounted Dynkin integration bounds every continuation by $w$, with equality for this rule. At zero this identifies $W_m$, and at any cut it proves (CC).
\end{proof}

\subsection{Independent projects}\label{sec:converse}

Take $r=1$. For any other $r$, multiply flows, rates and coupon by $r$, leaving fees and values unchanged. Use independent chains and give unused projects constant zero flows. Boundedness gives (I), independent finite-state chains give (RC) and (QL), and Lemma~\ref{lem:witnessCC} gives (CC). For retirement at $m=0$ or $m=c$, check that $w$ dominates stopping and switching and that each feasible operating residual $g_k+(Q^k-I)w$ is nonpositive. Discounted Dynkin's formula with impulses then verifies any rule attaining equality throughout. Residuals mix linearly, so every optimum uses only tight switches, stops only at contact and spends zero time on strictly inferior actions.

\paragraph*{A positive fee, arbitrary clocks.}
Take $d(j,i)=\Lambda>0$, measure money in units of $\Lambda$, and write $\rho=d(i,j)/\Lambda$. Start with business $i$ paying 1 forever. Trial $j$ pays $45/32+2\rho$ until a rate-one resolution on its own clock, then $15/16$ or zero with equal probability. Set $c=7/8$. With $k$ installed the value is
\[
 w(k)=\max\{m,1-d(k,i)/\Lambda,h-d(k,j)/\Lambda\},
\]
where $h$ is $15/16$ after success, $m$ after failure, and
$[45/32+2\rho+(15/16+m)/2]/2=15/16+\rho+m/4$ before resolution. The triangle inequality gives the switch inequalities. At $j$ the unit return fee makes $w(j)=h$, attained by operating until failure and then stopping. At $i$ both revealed values are 1, so the unresolved business residual is $(1+\theta_j)(1-w(i))$, zero for production and strictly negative for equity. Revelation never raises $w$, so unused actions have nonpositive residuals, strictly negative for equity. A shortest route to a maximizing destination followed by its optimal action attains each maximum.

Initially $w(i)=37/32>1$ for equity. Only the trial term attains that value, so tight switches must follow a shortest route to $j$. The strict residuals force immediate entry at cost $\rho$ and trial operation until resolution. Returning nets zero even after free transit, since $d(j,k)=0$ implies $d(k,i)\ge\Lambda$. Hence success entails perpetual trial operation and failure leads to immediate default with zero recovery. Hence default has probability $1/2$, $z=1/4$, $S=37/32-c=9/32$, $B=3c/4<c$, and $\alpha=1-S-B=1/16$.

\paragraph*{Free switching and changing idle projects.}
Outside $\{\mathbf0,\mathbf1\}$ choose distinct coordinates with speeds $s=\max_i\theta_i$ and $t=\min_i\theta_i$, breaking ties arbitrarily. The business at $s$ pays 1 until it crashes to zero at rate 2. The trial at $t$ resolves at rate 1 to perpetual flow 2 or zero with equal probability. Both rates are per unit of the respective project clock. Set $c=1/2$ and choose the initial trial flow
\[
 a=\frac{12+21s+30t+33st}{24(1+s)(1+t)}\in[1/2,1]
\]
to make the two actions tie at $m=1/4$. After success take 2 forever. After failure the live business is worth $A=(1+2m)/3$ and after a crash the pending trial is worth $P=(a+1+m/2)/2$. Both exceed $m$. The respective zero-flow alternatives have residuals $2s(m-A)-A<0$ and $-(1-t)P-ta<0$. After both losses all flows are zero, so equity strictly prefers default.

Write $L=1+A/2$ for expected continuation at resolution with the business alive. Running the business or trial until the first jump gives, respectively,
\[
 H_m=\frac{1+2P+tL}{3+t},\qquad
 J_m=\frac{a+2sP+L}{2+2s}.
\]
Their maximum exceeds $m$ and satisfies both operating inequalities. At $J_m$ an unused action has residual $-a-(1-t)(L-J_m)<0$ since $L\ge\max\{a,P\}$, and its residual decreases in the candidate value. Subtraction gives
\[
 H_m-J_m=(1/4-m)\frac{2(s-t)+s(1-t)}{12(1+s)(3+t)} .
\]
Since $s>0$ and $t<1$, the productive firm starts the business and every equity optimum starts the trial. Their continuation rules after the first jump coincide until default. Thus $S=J_c-c>0$, $\alpha=H_0-J_0>0$, and default occurs when both trial failure and a crash have occurred. This has probability $1/2$ and zero recovery. Hence $B=c(1-z)<c$, with $z=\partial_m J_m=(2+3s)/[12(1+s)]$.

These firms rule out even the weaker requirement in every excluded independent class. At the two endpoints with free switching, Theorem~\ref{thm:main} applies directly (at $\tht=\one$, (I) implies \eqref{eq:exoint}). This proves part~(i). Since $\mathcal C_{\rm ind}\subseteq\mathcal C_{\rm dep}$, only free switching with $\tht=\mathbf0$ remains for necessity in part~(ii).

\subsection{Rested projects with shared news, and part~(ii)}\label{sec:cross}

With free switching and rested projects, take $r=1$ and $c=11/5$.
Projects $A,B$ pay $(f_A,f_B)=(7/5,2)$ until independent exponential
completion times $E_A,E_B$ on their own clocks, with rates
$(\lambda_A,\lambda_B)=(2,1)$. Both reveal the same quality $Q$ upon completion and pay $4Q$ thereafter. The quality is independent of the completion times and equally likely to be zero or one. Each marginal is a three-state Markov
chain (pending, good, bad). Extra projects have constant states and zero flows.

\begin{lemma}[Posterior and intensities]\label{lem:posterior}
Under every admissible allocation the posterior $p$ of $Q=1$ is
$1/2$ until the first completion and $Q$ thereafter. Pending project
$i$ completes with good and bad intensities $\lambda_i a_i p_-$ and
$\lambda_i a_i(1-p_-)$, respectively. Completions never coincide.
\end{lemma}
The joint proof in Appendix~\ref{sec:witnessCC} applies since completion times are independent of quality, and gives (RC). Lemma~\ref{lem:witnessCC} gives (CC), and bounded flows give (I).

Measure surplus over $h$. For production and equity set $h=0,c$, respectively. Good news gives
$4-h$ by operating the completed project forever. After bad news the
remaining project $j$ is known to fail and is worth
$(f_j-h)^+/(1+\lambda_j)$ with the right to stop. Working $i$ until
the first report and then optimizing gives
\[
 D_i(h)=\frac{f_i-h+\frac12\lambda_i
 [4-h+(f_j-h)^+/(1+\lambda_j)]}{1+\lambda_i},\qquad j\ne i.
\]
The pairs $(D_A,D_B)$ are $(32/15,127/60)$ and $(1/3,7/20)$.
At each pair's maximum $w$, the operating residual for $i$ is
$(1+\lambda_i)(D_i-w)$, strictly negative for the inferior choice.
Extra projects have residual $-h-w<0$.
Hence the productive firm starts with $A$ and every equity optimum
runs $B$ until completion, defaulting exactly on bad news. Default has
probability $1/2$, $z=1/4$, recovery $7/15$ and debt value
$3c/4+(7/15)/4=53/30<c$. With efficient completion the productive
loss is $32/15-127/60=1/60$.

Scaling rates, flows and coupon by $r$ preserves these values.
Together with part~(i) this proves necessity even for the weaker
requirement. Free switching and $\tht=\one$ give exogenous opportunities
under any dependence, so Theorem~\ref{thm:main} proves sufficiency.

\section{Switching fees}\label{app:fees}\label{app:fee-R}\label{app:fee-general}

\paragraph*{Grid approximation.}
Use the grid approximation of Appendix~\ref{app:rested} for both values, now cutting the simulated intervals also at switches. Bound the horizon and number of costly switches first by (I) and fee integrability. Free moves between distinct classes cannot cycle, since a cycle would merge them. Maintain the lead only in the installed class and copy switches in order, shortcutting instantaneous cascades by the triangle inequality. At each cut the physical date still exceeds the simulated date by at most $2Nh$. Each grid or replay increment, including a fractional step, is chosen at the current corner and advances it, preserving admissibility as in Lemma~\ref{lem:extension}.

\begin{proof}[Proof of Theorem~\ref{thm:fees}]
Put $D=\sum_j\max_i d(i,j)$. We prove $\alpha\le q+Dz$. Normalize $\min_i o_i=0$ by adding the minimum exit fee to each entry fee, taking both exits zero for two projects. Put $f_i=o_i+e_i$, $F=\sum_i f_i$ and $O=\max_i o_i$. Then $F+O\le D$. Indeed for $N\ge3$, order $o_1\ge\cdots\ge o_N=0$. Then $D-\sum_i e_i=(N-1)o_1+o_2\ge\sum_i o_i+O$. For $M\le O$ use $V\le W_M$ and $V_T\ge0$ to get $\alpha\le q+Mz$. Hence take $M>O$.

Let $P$ be a bounded grid plan ending at $S$, on the same paths as the equity policy, with independent seeds. A visit is a consecutive stay, possibly of length zero initially. Subtract the coupon from flows, add $r o_i$ while running $i$, and charge only $f_j$ on entry into $j$ from another project. Relative to receipts net of the coupon, this adds $o_a-e^{-rS}o_b$ from initial label $a$ to terminal label $b$, by summation over switches. Call the resulting receipts surplus receipts.

\paragraph*{Grid accounting.}
For these flows write $s_i$ for stand-alone surplus and $S_i$ for joint surplus with $i$ installed. These grid values follow by increasing finite-horizon recursion and (I). Each exceeds or equals the expected sum of one step's discounted surplus flow on $i$ and its discounted continuation value, conditional on the current record. Call these differences $\lambda_i$ and $l_i$, respectively. By optimal stopping $\lambda_i=0$ wherever $s_i>0$. Call the first local grid zero $\tau_i$ of $s_i$ contact. Work before contact is early and the rest late.

To value early work, freeze each project's state at contact. Use $S_i$ during the early part of a visit to $i$ and $U=\max(0,\max_j(S_j-f_j))$ between early parts. Add the discounted value to cumulative discounted early flows net of fees for arrivals before contact. Independence preserves the step identities on the frozen states. An early step costs $l_i$ in conditional expectation. Ending an early part costs $S_i-U$, zero at contact as shown below. Entering early costs $U+f_i-S_i$, except at the initial installation. A late step costs $(1-e^{-rh})U$ and stopping costs the remaining $U$. Let $\mathcal A$ sum these nonnegative losses, discounted to date zero. Expected net early receipts are at most $S_a-\E\mathcal A$, with $S_a\le W_M-M+o_a$ by the change of flows and fees.

Late flows have expectation at most $-\E\mathcal L$, where $\mathcal L$ sums discounted $\lambda_i$ on late steps. Each project's late work starts at zero surplus and interruptions reduce its discounted surplus.

\paragraph*{Replay.}
At finite default creditors simulate $P$ from the beginning using the inherited observations. Call visits in $P$ virtual and those made by creditors physical. When a simulated step goes beyond the recorded history, switch if needed and supply the missing work. At the end of every visit requiring work, continue to the next grid zero of $s_i$, including the current age, and store the extra history. If no such zero comes, continue forever. On first use round each inherited age up to the grid by working the remaining fraction, losing at most $O(h)$ in total by the flow floors.

The physical clocks dominate the simulated ones, so abandonment is weakly later. The conditional step identities apply by Lemma~\ref{lem:handover}. Every extension step has $\lambda_i=0$. Every other full step with positive $\lambda_i$ copies a late step at the same age weakly later. Put $w_i=h\lceil A_i(T)/h\rceil$ at finite default and $w_i=\infty$ otherwise. Let $b_i$ be the date of reaching $w_i$ on first use ($\infty$ if unused) and put $C=\sum_i e^{-rb_i}s_i(w_i)$, with absent terms zero. Subsequent runs start at zero and all runs end at zero or infinity. Summing gives expected replay surplus before fees of at least $\E[C-\mathcal L]-O(h)$. At infinity the expected discounted continuation vanishes by (I), bounded by the expected tail of absolute local surplus flows.

\paragraph*{Comparing receipts.}
Let $J$ be the sum of $P$'s discounted entry fees for arrivals at or after contact. Creditors start with $k$ installed at default and install $b$ when the replay ends at $S'$. Let $H$ sum the discounted entry fees $f_j$ in replay, including $f_b$ for a final switch to $b$. Put $\Delta(t)=e^{-rt}(M-o_b)$. If $T=\infty$, set $S'=\infty$ and $C=H=0$. Restoring the original flows and fees and applying (CC) at $m=0$ gives
\[
\begin{aligned}
 \E R^P_S &\le W_M-\E[\mathcal A+\mathcal L+J+\Delta(S)],\\
 \E[e^{-rT}V_T]&\ge \E[C-\mathcal L-H+e^{-rT}(M-o_k)-\Delta(S')]-O(h).
\end{aligned}
\]
The late losses $\mathcal L$ cancel. Since $S'\ge S$ and $M>O$, $\Delta(S')\le\Delta(S)$. Using $\E R_T=W_M-Mz-q$ and putting $K=\E[H-J-C-\mathcal A]$ gives
\[
 \E R^P_S-\E[R_T+e^{-rT}V_T]\le q+\E[e^{-rT}o_k]+K+O(h).
\]

\paragraph*{Paying for repeat visits.}

Write $B_i$ for $U$ without project $i$. Then
\[
 B_i\le U\le S_i\le B_i+s_i,\qquad U\le B_i+(s_i-f_i)^+ .
\]
Indeed the other projects contribute at most $B_i$ by their own recursion, holding $B_i$ while $i$ runs. Project $i$ contributes at most $s_i$ by its stopping inequality, or $(s_i-f_i)^+$ if entry is due, by conditioning at first entry.

Thus $S_i=U$ at contact and the entry loss $U+f_i-S_i$ is at least $f_i-p_i$ for $p_i=\min(s_i,f_i)$. For any suffix of an early visit from local age $x$ to $y$, ending at departure or contact, let $G$ sum its discounted $l_i$ and departure loss in start-date units. With $\beta=e^{-r(y-x)}$,
\[
 \E_x G\ge \E_x[\beta p_i(y)]-p_i(x).
\]
Indeed expected flows are $s_i(x)-\E_x[\beta s_i(y)]$. Subtract these and $\E_x[\beta U(y)]$ from $S_i(x)$ and use the same $B_i$ at both ends. If $s_i(x)>f_i$ use $G\ge0$.

Charge the first paid entry into $i$, even a terminal installation, against $f_i e^{-rT}$. Inheriting $k$ leaves its allowance intact. Later entries are repeats. A repeat on a late virtual arrival costs no more than the corresponding fee in $J$. At most one other repeat per project needs payment. The first run reaches at least $\tau_i$, so a repeat starting virtually before $\tau_i$ must cross it or install the terminal label.

Consider the first virtual visit requiring new work on $i$. If $w_i<\tau_i$, apply the suffix inequality from $x=w_i$ to the end of this visit capped at $\tau_i$, a stopping age $y$ possibly equal to $x$. Weight it by $e^{-rb_i}$ before knowing whether a repeat occurs. To see why this is valid, let $\mathcal K^i_u$ be the completed field generated by $i$'s history through age $u$, all other paths and both seeds. Lemma~\ref{lem:handover} at $T\wedge n$ and its stopped-field inclusion give
\[
 \{T\le n,\ A_i(T\wedge n)\le u\}\in\mathcal K^i_u .
\]
Taking the union over $n$ and rounding up gives a stopping age $w_i$, infinite if $T=\infty$. The request, prior extensions on other projects and $b_i$ are known at $w_i$ because none requires observations of $i$ beyond that age. Independence preserves the step identities.

Conditioning on $\mathcal K^i_{w_i}$ and using $s_i(w_i)\ge p_i(w_i)$ gives
\[
 e^{-rb_i}\bigl(s_i(w_i)+\E_{w_i}G\bigr)
 \ge \E_{w_i}\bigl[e^{-r(b_i+y-w_i)}p_i(y)\bigr].
\]
The first term comes from $C$. The suffix losses in $\mathcal A$ are discounted from the virtual start of the suffix, no later than $b_i$. If the exceptional repeat occurs, $y<\tau_i$ and the next virtual arrival, even if skipped, supplies the complementary $f_i-p_i(y)$ through its entry loss. Both that arrival and $b_i+y-w_i$ precede or coincide with the physical repeat. On paths without a repeat the term inside the expectation is nonnegative. The suffix uses only step and departure losses, so the entry loss is counted only once. Thus $K\le Fz$. Optimizing over $P$ and letting $h\downarrow0$ gives
\[
 \alpha\le q+\E[e^{-rT}o_k]+Fz\le q+(F+O)z\le q+Dz .
\]
At an equity optimum $q=0$.

\emph{Sharpness.} Take $r=1$, unit fees, $0<\delta<1$ and $c=2+3/(1-\delta)$. Spells are independent exponentials in operating time. Each project starts with a high spell of rate one paying $c+2$. On $N-1$ ordinary projects a spell of rate $\delta/(1-\delta)$ paying $c$ follows, then the flow is zero. The last project then pays two forever. Start on an ordinary project. Each high spell earns one above the coupon in present value, exactly the entry fee. Equity surplus one with a high project installed and zero otherwise satisfies the Bellman inequalities. Run the high spells only, starting on the installed project and ending on the last, then default. This attains equality and gives $z=2^{-N}$.

At default $N-1$ coupon spells remain. With $j\ge1$ left, creditors starting on a dead or permanent project recover $L_j=-1+c(1-\delta)+\delta L_{j-1}$, where $L_0=1$ from a dead project. An installed coupon spell gives $L_j+1$. These values satisfy the Bellman inequalities since $L_j$ increases and $L_1>2$. Thus $L_j=c+(2-c)\delta^j-\sum_{k=0}^j\delta^k$. Finishing each ordinary project in one visit and then keeping the last gives a feasible productive payoff $c+1+(2-c)z\delta^{N-1}$. Subtracting the completed payoff $c+1+z(L_{N-1}-c)$ gives $\alpha\ge z\sum_{k=0}^{N-1}\delta^k$. Let $\delta\uparrow1$. A perturbation in Supplement~\ref{app:fee-number} gives the same limit for every equity optimum.
\end{proof}

\section{Idle projects and shared news}\label{app:idle}

We allow idle speeds to depend on the active project. The bound below implies Proposition~\ref{prop:idle} since $d_r\le\kappa$. Common rules are required in addition to (CC).

\begin{proposition}[Idle projects and shared news]\label{prop:idle-general}
Condition on initial public information. Impose Assumption~\ref{ass:standing} under both laws below with the specified clocks. Switching is free. Each project brings no news at foreseeable times, as in (QL). Each flow lies in $[0,\bar g]$.
Working on $j$ runs its own clock at speed one and clock $i\ne j$
at speed $\theta_{ij}\in[0,1]$. Effort shares time-share these speeds.

Let $P$ be the joint law of the full local histories and $Q$
be the product of its marginals. Both firms use nonanticipating
rules on raw observations, with independent randomization.
These rules represent each firm's admissible policies and admit
measurable pasting of arbitrarily nearly optimal creditor
continuations at the full inherited history.

Put $G=\bar g/r$, $M=c/r$, $m=\min\{M,G\}$, and
$\eta=\max_j\sum_{i\ne j}\theta_{ij}$. For a stopped rule $s$,
write $z_I=\mathbb E_I e^{-rT}$, with zero discount at infinity.
Let $\mathbf e$ be an independent rate-$r$ exponential time hidden from the
firm. Let $d_r$ be the supremum over rules of the total variation
distance between the two laws of $(\mathbf e,\mathcal O_{\mathbf e})$, where the record
includes all observations, the seed, actions, and any handover through
$\mathbf e$. The rules include operation after handover and abandonment.

Every operating and default rule satisfies
\[
 \alpha_P(s)\le q_P(s)+\eta\big[(2+z_Q)G-z_Qm\big]
                    +2Gd_r+\min\{Gd_r,G-m\}.
\]
With independent projects $P=Q$, so $d_r=0$, $z_Q=z_P$ and the bound is $q_P(s)+\eta[(2+z_P)G-z_Pm]$. With rested projects $\eta=0$ and the bound is at most $q_P(s)+3Gd_r$.
In all cases $0\le\alpha_P(s)\le
\min\{V_P,q_P(s)+Mz_P\}$ and $d_r\le\|P-Q\|_{\rm TV}$,
with total variation normalized to $[0,1]$.
Every equity optimum loses at most $3G(\eta+d_r)$.
If $c>\bar g$, every equity optimum defaults immediately and loses zero.
\end{proposition}

\begin{proof}[Proof of Proposition~\ref{prop:idle-general}]
First take $c\le\bar g$, so $m=M$. Write $W_I$ for retirement value.
For a full productive rule $d$, let $J(d)$ be its discounted operating
receipts, with zero flow after abandonment. For a prefix $s$, let
$E(s)$ be its gross retirement receipts. These pay operating flow
before $T$ and flow $c$ thereafter. For a creditor continuation $k$,
let $B(s,k)$ pay flow $c$ before $T$ and the continuation's operating
flow thereafter. Put $B_I(s)=\sup_k\mathbb E_I B(s,k)$.

The completed payoff is $\E_I E(s)+B_I(s)-M$. Hence $\alpha_I(s)-q_I(s)=V_I-W_I+M-B_I(s)$ at any coupon. Subtracting across laws gives
\begin{align*}
 \alpha_P(s)-q_P(s)
  ={}&\alpha_Q(s)-q_Q(s)+(V_P-V_Q)\\
     &+(W_Q-W_P)+(B_Q(s)-B_P(s)).
\end{align*}

Use the same rule on raw histories under both laws, with admissible decisions even off its original support. The stopped record is a common measurable function of local paths, seed and $\mathbf e$. Adjoining independent variables preserves total variation and applying a common function cannot increase it. Hence $d_r\le\|P-Q\|_{\rm TV}$.

The expected discounted integral of a bounded flow $g$ equals $\E[g(\mathbf e)]/r$. For $J,E,B$ the record reveals this flow at $\mathbf e$ and it lies in $[0,\bar g]$. Expected receipts thus differ by at most $Gd_r$. Taking suprema gives
\[
 V_P-V_Q\le Gd_r,\qquad W_Q-W_P\le Gd_r,\qquad
 B_Q(s)-B_P(s)\le Gd_r.
\]
For the last comparison, paste a $Q$-continuation within $\delta$ of
$B_Q(s)$ to the fixed prefix. Run the entire rule under $P$ at its
own handover and let $\delta$ decrease to zero. Also $W_Q\le G$ and
$W_P\ge m$, so $W_Q-W_P\le G-m$.

We now bound $\alpha_Q-q_Q$ at the actual speeds. Put $b_i(a)=\sum_{j\ne i}a_j\theta_{ij}$. Then
\[
 \sum_i b_i(a)=\sum_j a_j\sum_{i\ne j}\theta_{ij}\le\eta .
\]
The maximum is attained by concentrating effort on a maximizing
column. If $\theta_{ij}=\theta_i$ for $j\ne i$, it equals
$\sum_i\theta_i-\min_i\theta_i$. Under $Q$ clock $i$ runs at rate
$a_i+b_i(a)$, so the total clock $S(t)=\sum_iA_i(t)$ satisfies
$t\le S(t)\le(1+\eta)t$. Write $w_\ell$ for the rested value under $Q$ at retirement payment $\ell$, the supremum of finite grid values in Appendix~\ref{app:rested}. At actual speeds write $W^\theta_\ell$ for this retirement value, so $V_Q=W^\theta_0$ and
$W_Q=W^\theta_m$. Put $U^0=w_m-w_0$ and $\lambda=\eta/(1+\eta)$.
Under $Q$, (RC) follows by factoring conditional expectations of products, using marginal right-continuity and taking backward martingale limits.

\emph{Time change.} The total clock is continuous, strictly
increasing and onto; its inverse $D_s$ is a calendar stopping time.
The normalized clocks $\widetilde A(s)=A(D_s)$ are continuous,
nondecreasing and sum to $s$. They form an admissible rested allocation. Lemma~\ref{lem:handover} and $\{D_s\le t\}=\{\widetilde A(s)\le A(t)\}$ give
$\F(\widetilde A(s))=\G_{D_s}$; left difference quotients supply the
efforts. A handover time $T$ becomes $S(T)$, at the same state $X_T$.
Under $Q$ the rested firm that follows $\widetilde A$ meets the same
local states at the same local times. It collects the flows of all
clock advances, $\sum_i(a_i+b_i)g_i\ge\sum_ia_ig_i$ per unit of
calendar time, discounted at $e^{-rS(t)}$ rather than $e^{-rt}$.
Hence
\[
 V_Q\le w_0+\bar g\int_0^\infty\bigl(e^{-rt}-e^{-r(1+\eta)t}\bigr)\,dt
      =w_0+\lambda G .
\]

\emph{The option along the actual clocks.} Apply Lemma~\ref{lem:path} under $Q$ at $C=\widetilde A(S(T)\wedge n)$ with payment $m$. Bounded convergence gives $\E_Q[e^{-rS(T)}U^0(X_T)]\le U^0(x)$. Since $0\le U^0\le m$,
$S(T)\le(1+\eta)T$ and $e^{-y}-e^{-(1+\eta)y}\le\eta(1-e^{-y})$ for
$y\ge0$, with $z=z_Q$,
\[
 \E_Q\bigl[e^{-rT}U^0(X_T)\bigr]-U^0(x)\le\eta m(1-z).
\]

\emph{Lower bounds.} For every state and $0\le\ell\le G$,
\[
 W^\theta_\ell\ge w_\ell-\lambda(G-\ell).
\]
Under $Q$ with the actual speeds, implement a rested grid plan of mesh $h$ on
the same paths and seed. Let $B$ be its clocks. When the rule
requests a spell of length $h$ on project $j$, skip the part
$\min\{h,A_j-B_j\}$ that $j$ has already traversed while idle, and
operate $j$ for the rest. Skipping takes no time, and the skipped
history is already observed. The actual clocks therefore stay at or
above the rule's, and its next decision can be made. Let $K(v)$ be
the length skipped and $t(v)$ the real time when the rule's time is
$v$, with $K$ held constant after the rule retires at $\sigma$. Then
$t(v)+K(v)=v$, and since skips on a project are covered by its
earlier idle advances, $K\le\eta t$. Hence $K(v)\le\lambda v$.

Retire also when $K$ first reaches an independent exponential
time with rate $r$. Given the paths, work performed at the rule's
time $v$ survives with probability $e^{-rK(v)}$ and is discounted at
$e^{-rt(v)}$; the product is $e^{-rv}$. Write a payoff as
$\ell+\int e^{-rt}(\text{flow}-r\ell)\,dt$, and let $f$ be the rule's
flow less $r\ell$. The rule's payoff then exceeds the expected payoff
of its implementation by
\[
 \int_0^\sigma e^{-rv}f(v)\,dK(v)
  \le(\bar g-r\ell)\,r\!\int_0^\infty e^{-rv}K(v)\,dv
  \le\lambda(G-\ell).
\]
This proves the lower bounds, from every state.

\emph{Combination.} Fix the transplanted prefix under $Q$. Under this
law the state vector is sufficient at handover
(Lemma~\ref{lem:handover}). The accounting identity, the bounds on
$V_Q$ and $W_Q$, and $m-w_0\le U^0$ give
\begin{align*}
 \alpha_Q-q_Q
 &=V_Q-W_Q+\E_Q[e^{-rT}(m-V_Q(X_T))]\\
 &\le\lambda[(2+z)G-m]+\E_Q[e^{-rT}U^0(X_T)]-U^0(x)\\
 &\le\lambda[(2+z)G-m]+\eta m(1-z)\le\eta[(2+z)G-zm].
\end{align*}
The three comparisons now give the bound under $P$, including $P=Q$ or $\eta=0$.

If $c>\bar g$, hold the rule fixed, including any coupon in its instructions. Immediate retirement is optimal at both $c$ and $\bar g$, so
\[
 q_P(s;c)-q_P(s;\bar g)=(M-G)(1-z_P)\ge0.
\]
The completed loss is unchanged, giving the bound with $m=G$. At $c>\bar g$ net equity receipts are at most $-(M-G)(1-z_P)$. An optimum therefore defaults immediately and loses nothing.

Finally, feasible creditor completion and nonnegative flows give
$0\le\alpha_P\le V_P$. The actual-firm accounting identity also gives
\[
 \alpha_P-q_P=\mathbb E_P[e^{-rT}(M-V_{P,T})]-(W_P-V_P)\le Mz_P.
\]
At an equity optimum $q_P=0$. Since $(2+z_Q)G-z_Qm\le3G$,
the stated optimum bound follows for every selection.
\end{proof}

\section{Proof of Proposition~\ref{prop:debt-maturity}}\label{app:maturity}

\subsection{Part~(a)}\label{app:maturity-exist}

Rescale time so $r=1$. Fix a schedule from Section~\ref{sec:maturity}. Coupon rates are measurable and uniformly bounded, including after an unannounced exponential date when they may depend on arrival and elapsed time. Identify rates equal almost everywhere and ignore zero payments. Shareholders may surrender at any time, including just before payment. Paying preserves all remaining terms. Theorem~\ref{thm:main} covers consols, including zero debt.

\emph{Verification.} All examples have two independent rested finite-state chains with free switching (Lemma~\ref{lem:witnessCC}). Solve backward, starting with any post-arrival problem. At each payment replace equity by its excess over the payment, floored at zero. On an interval ending at $b$ with terminal equity $R$, let $\psi$ be the pending arrival rate and $G(t)$ the equity upon arrival, both zero if none. For generators $Q^i$, a bound $L$ on exit rates and $k=1+\psi+L$, solve coordinatewise
\[
\begin{aligned}
 F(t)&=\max_i\{g_i+(Q^i+LI)S(t)\}-c(t)+\psi G(t),\\
 S(t)&=\sup_{t\le v\le b}\left\{\int_t^v e^{-k(s-t)}F(s)\,ds
 +\one_{\{v=b\}}e^{-k(b-t)}R\right\},
\end{aligned}
\]
omitting the terminal term at infinity. This contracts bounded measurable functions by $L/k$ since $Q^i+LI$ is nonnegative with row sums $L$. Rational deadlines and the endpoints suffice, giving measurable solutions. The running supremum gives local absolute continuity and
$S'+F-kS\le0$ almost everywhere, with equality off zero. Discounted integration as in Appendix~\ref{sec:converse}, including drift $\psi(G-S)$ before arrival, verifies optimality. Work a measurable maximizer of $g_i+Q^iS$ until first zero, choosing whether to pay at each due date before continuing. Between jumps its clocks are deterministic given the history, so running on truncated local paths tests the stopping-point condition. By continuity, a strict ranking at issue with $S>0$ persists briefly without news. Every optimum then uses the winner for positive expected time and incurs strictly positive productive slack if the productive ranking is reversed. Below $S$ denotes initial joint equity.

\emph{Scheduled payments.} Let $M_d$ be the conditional present value of remaining promises at a payment-history stopping time $d$, including payments then due. For a nonconsol $m=M_0>0$. Splitting payments at surrender gives equity on permanent flow $a$ as
$s(a)=a-m+\sup_d\E[e^{-d}(M_d-a)]$, allowing $d=\infty$.

If $s(m)>0$, offer flow $m$ and a trial paying $f=m-\lambda(b-m)+\varepsilon$ until a rate-$\lambda$ upgrade to permanent $b$ above all remaining promises, so $s(b)=b-m$. Choose $\lambda>0$ small and $0<\varepsilon<\lambda s(m)$ so $f>0$. The trial's productive value is $m+\varepsilon/(1+\lambda)$. Its advantage for equity is $f-m+\lambda(b-m-S)=\varepsilon-\lambda S<0$ since $S\ge s(m)$.

If $s(m)=0$, then $M_d\le m$ almost surely for every $d$ (surrender only on a violation). Strict inequality holds for positive expected duration. Otherwise the right-continuous value net of payments just made would be identically $m$, ruling out positive principal by the bound before payment. But then $e^{-t}m+\int_0^t e^{-s}c(s)\,ds$, the conditional value at issue prices of all promises, is a continuous finite-variation martingale. It is constant, forcing $c=m$ almost everywhere.

Take two businesses paying $a$ until expiry at rates $0<\ell<h$. Servicing debt until a lone business $i$ expires gives, by splitting at expiry,
\[
 y_i=a-m-i\E\int_0^\infty e^{-(1+i)t}(a-M_t)\,dt.
\]
Fix $h$, choose $a>m$ close enough that $y_h<0$, then $\ell$ so $a/(1+\ell)>m$. With only business $i$ live, equity $s_i$ satisfies $s_h\ge0>y_h$ and $s_\ell=y_\ell$. Indeed, paying until slow expiry remains worth at least $a/(1+\ell)-m>0$ while live, and operating beats idling since $a-\ell s_\ell(t)\ge a-\ell a/(1+\ell)>0$. By the survival law of the sum of lifetimes, paying until both expire gives $y=(hy_\ell-\ell y_h)/(h-\ell)>0$. Thus $S\ge y$ and the slow business's equity advantage is
\[
 \ell(s_h-S)-h(s_\ell-S)=(h-\ell)(S-y)+\ell(s_h-y_h)>0.
\]
Raise the fast flow slightly. All equity values change by at most that increment, but production strictly favors collecting it first.

\emph{Value-dependent repayment.} Fix a common measurable rule $0\le D(v)\le v$ for repayment at maturity. Under either maturity law suppose every firm admits an efficient equity optimum with coupon $c$ until $H$ and repayment $D(V_H)$. Consider productive ties in these two types of firm. Live flows exceed $c$ and terminal equity is nonnegative, so equity continues until maturity or exhaustion. The two orders yield the same production and coupon cost. If their expected discounted repayments differed, slightly lowering the preferred project's flow as below would make the other order uniquely efficient. The strict equity ranking would persist because the repayment arguments stay fixed and only flows and probabilities change continuously. This would contradict the hypothesis.

For the upgrade take a safe flow $x>c$, a success flow $z>x$ and trial flow $x-\lambda(z-x)>c$. Lowering either initial flow leaves values $x,z$ unchanged. The repayment difference is $\E[e^{-H}(1-e^{-\lambda H})][D(z)-D(x)]$, so $D=K$ above $c$.

For $0<x\le c<y$, take common flow $f>y$ and expiry rates $f/x-1,f/y-1$. Lone values are $x,y$ and joint value $v=x+y-xy/f>y$. Reduce the preferred business's rate by $\delta$ and flow by $\delta$ times its lone value. Lone values persist, and the unchanged business first still gives $v$, strictly more than the reverse. At the tie both orders exhaust together on common lifetimes. Starting with $y$ replaces $K$ by $D(x)$ exactly when this order leaves only $x$ live at maturity, an event of positive probability. Thus $D(x)=K$. Since $0\le D(v)\le v$, $D\equiv0$. A positive coupon ending at $H$ is already ruled out above, leaving only zero debt.

\subsection{Part~(b)}\label{app:maturity-bound}

Let $\mathcal E_\pi$ denote equity under the bond for $(\pi,\tau)$, $T=\tau\wedge H$ and $J_\pi(Y)=\E_\pi[e^{-rH}\one_{\{\tau\ge H\}}Y]$. For any independent maturity set $m=b=c/r$. For an unannounced exponential maturity we can instead take $m=(c+\psi P)/(r+\psi)$ and $b=P$. In either case changing the coupon to $rm$ and adding $b-m$ to equity's maturity payoff leaves $\mathcal E_\pi$ unchanged. Indeed, in the second case $rm-c=\psi(P-m)$ and $J_\pi(1)=\psi\E_\pi\int_0^T e^{-rt}\,dt$ by the arrival intensity.

Set $Y_H=\min\{P,V_H\}+U_m(H)$. Adding back lost production gives
\begin{equation}\label{eq:matcompare}
\begin{aligned}
 &\mathcal E_\pi+\alpha^{\pi,T}-J_\pi(b-Y_H)\\
 &\quad=V-m+\E_\pi[e^{-rT}\one_{\{\tau<H\}}(m-V_T)]+J_\pi(U_m(H))\\
 &\quad\le V-m+U_m(0)=W_m-m .
\end{aligned}
\end{equation}
Use $m-V_T\le U_m(T)$ and \eqref{eq:nodrift} conditional on $H=h$ under either hypothesis of Theorem~\ref{thm:main}. Until $h$ the rule sees only histories, its seed and survival. For the same optimal consol rule $*$ at coupon $rm$ truncated at every $h$, $W_m(T)=m$ at early default and \eqref{eq:optionpath} and \eqref{eq:nodrift} force both zero loss and equality in \eqref{eq:matcompare}.

Write $q_\pi=\sup_{\pi'}\mathcal E_{\pi'}-\mathcal E_\pi$. By \eqref{eq:option} and $W_m\ge m$, $\min\{P,m\}\le Y_H\le P+m$. This interval contains $b$, so $J_\pi(1),J_*(1)\le d_H$ imply
\[
 \alpha^{\pi,T}\le q_\pi+J_\pi(b-Y_H)-J_*(b-Y_H)
 \le q_\pi+d_H\max\{P,m\}.
\]
At an optimum $q_\pi=0$. For exponential $H$, $m=(1-d_H)c/r+d_HP$ improves the bound if $P<c/r$.

\emph{The second bound.}\label{app:maturity-share} Take a productive plan worth $V-\varepsilon$ or more, with clocks $B$, independent of $H$. After $T$, repeat its effort schedule on the same paths. With $u=A(T)$, the new clocks $u+B(s)$ at $T+s$ reveal all decisions through $B(s)$, including when to abandon. Fix $H$. On $\{u\le v\}$, Lemma~\ref{lem:handover} makes $u,T$ known at corner $v$. For $t\ge T$ test $u+B(t-T)\le v$ there by testing $B(q)\le v-u$ for rationals $0\le q<t-T$, using continuity and observability of $B(q)$ on $\{B(q)\le v\}$.

Match receipts by project and local age. Every unit worked at $s$ in the plan is worked exactly once by $T+s\le H+s$, possibly before $T$. Thus for nonnegative flows (CC) gives $V-\alpha^{\pi,T}\ge d_H(V-\varepsilon)$. Let $\varepsilon\downarrow0$. This works even under dependence for rested projects with free switching and flows determined by each project's own history. With floor $-a$, add $a$ to both streams forever, including after abandonment, to get $\alpha^{\pi,T}\le(1-d_H)(V+a/r)$.

\clearpage
\setcounter{section}{0}
\renewcommand{\thesection}{S.\arabic{section}}
\setcounter{page}{1}\renewcommand{\thepage}{S\arabic{page}}
\begin{center}
{\Large When Does Debt Distort Experimentation?\par}
\medskip
{\large Online supplement\par}
Gustavo Manso
\end{center}

\section{A given firm}\label{sec:firm}

Theorem~\ref{thm:converse} is about classes of technologies. Outside the two benchmarks some firm loses, but a given firm need not. This section shows that a firm's states, transition rates and idle speeds do not tell the two kinds of firm apart, and gives the comparison of magnitudes that does.

\begin{example}[Two close firms]\label{ex:close}
Let $r=1$ and let switching be free. A safe project pays 1. A trial pays $a\le2$ until it resolves and then pays 2 or 0 with equal probability; it resolves at rate 1 while worked and at rate $1/2$ while idle. Waiting with the safe project is worth $7/6$ and working on the trial is worth $(2a+3)/4$, so the productive firm strictly prefers to wait exactly when $a<5/6$. For $M<1$ debt is riskless and shareholders rank the two plans as the productive firm does, and for $M>2$ they default at once. For $1\le M\le2$ a failure leaves shareholders nothing, and they can end their coupon payments by defaulting, so an early resolution is worth at least as much to them as to the productive firm, and more when $M>1$. For such $M$, shareholders' retirement value before resolution is
\[
 W_M=\max\bigl\{M,\;1+M/6,\;(2a+2+M)/4\bigr\},
\]
from defaulting at once, waiting and working on the trial, so for $1\le M\le2$ the trial is optimal exactly when
\[
 6(1-a)\le M\le\tfrac23(a+1),
\]
an interval that is nonempty exactly when $a\ge4/5$; inside it they strictly prefer the trial. Take $0<\varepsilon<1/30$. In the firm with $a=4/5+\varepsilon$, every equity optimum loses $1/60-\varepsilon/2$ at every coupon inside a nonempty interval. The firm with $a=4/5-\varepsilon$ is run efficiently at every coupon. The two firms have the same states, rates and idle speed, and the productive firm strictly prefers to wait in both.
\end{example}

\subsection{The test}\label{app:test}

Fix a coupon and a finite controlled Markov firm with free switching (Appendix~\ref{sec:witnessCC}). Write $L_i=Q^i$ for the generator under activity $i$. The productive and equity slacks are
\[
 p_i=(r-L_i)V-g_i,\qquad e_i=(r-L_i)W_M-g_i.
\]
Consider a put struck at $M$ on the productive value $V$. Its holder chooses how to run the firm until exercise. For a prefix $b=(\pi,T)$ write $D_b=\mathcal P^{\pi,T}$ for the expected discounted exercise payoff in \eqref{eq:policy-shortfall}, and $\alpha_b,q_b$ for the two losses. From each state let $P=\sup_b D_b$ and $\underline P=\sup_{b:\alpha_b=0}D_b$. The second put permits only efficient operation. Working on activity $i$ for an instant costs $p_i(x)$ per unit time in production and changes the discounted value of the second put at rate $(L_i-r)\underline P(x)$. Comparing the two tests neutrality without solving for equity.

\begin{proposition}[The put on productive value]\label{prop:put}
We have $p_i-e_i=(L_i-r)U_M$ and $\underline P\le U_M=\sup_b(D_b-\alpha_b)\le P$. From $x$ some equity optimum is efficient exactly when $\underline P(x)=U_M(x)$. Every optimum is efficient exactly when in addition $D_b-\alpha_b<\underline P(x)$ for each prefix with $\alpha_b>0$.

From $x$ the comparison $\alpha_b\le q_b$ holds for every prefix exactly when $P(x)=U_M(x)$. Equivalent conditions are $P(x)=\underline P(x)$ and, separately, $\E_x[e^{-rT}U_M(X_T)]\le U_M(x)$ for all prefixes. These hold from every state exactly when $(L_i-r)U_M\le0$ everywhere for every $i$.
\end{proposition}

\begin{proposition}[Tests using efficient operation]\label{prop:tests}
From every state some equity optimum is efficient if and only if
\[
                 (L_i-r)\underline P(x)\le p_i(x)\qquad\text{for all }x,i.
\]
Every optimum is efficient from every state if and only if these inequalities hold and are strict wherever $p_i(x)>0$. The strong comparison $\alpha_b\le q_b$ holds everywhere if and only if $(L_i-r)\underline P\le0$ everywhere for every $i$.
\end{proposition}

\begin{proof}[Proof of both propositions]
Discounted Dynkin integration gives $\alpha_b$ and $q_b$ as expected discounted integrals of the respective nonnegative slacks $p_i,e_i$, weighted by effort, with $q_b$ also charging discounted $W_M-M$ at stopping. Lossless prefixes therefore use only activities with $p_i=0$ almost everywhere. Both puts are attained by the contraction in the proof of Lemma~\ref{lem:witnessCC}(b), replacing flows by zero and the stopping reward by $M-V$. Restricting the maximum state by state to efficient activities leaves the contraction bound unchanged. Stop if none qualify.

Subtract slacks and use $\alpha_b-q_b=D_b-U_M(x)$ from \eqref{eq:shortfall-objective}. Maximizing $D_b-\alpha_b$ gives $U_M(x)$ since $\min_b q_b=0$. Restricting to lossless prefixes gives the lower bound and ignoring losses gives the upper bound. Attainment gives the tests for efficient optima, with strictness ruling out each inefficient tie.

Thus $\sup_b(\alpha_b-q_b)=P(x)-U_M(x)$. When zero, an equity optimum is lossless and attains $P(x)$. Also $P$ dominates $U_M$ and cannot rise in discounted expectation, while $U_M\ge M-V$. This proves the fixed-state equivalences. Holding each activity briefly gives the generator condition, sufficient by discounted integration.

Since $V+\underline P\ge M$, nonnegative operating slacks $p_i-(L_i-r)\underline P$ imply $V+\underline P\ge W_M$, hence equality. Equality in turn requires these inequalities. Strictness excludes inefficient operation. If $p_i(x)>0$ and equity slack vanishes, holding $i$ until the next state change and then optimizing attains $W_M(x)$ yet loses $p_i(x)/(r-L_i(x,x))$, even at stopping indifference. Hold forever if the state never changes. Finally $\underline P=P$ exactly when all discounted drifts of $\underline P$ are nonpositive, by unrestricted put verification.
\end{proof}

\emph{The cutoff in Example~\ref{ex:close}.} For $a<5/6$ efficient operation waits. For $1\le M\le2$ the holder can exercise now or at failure, giving
\[
 \underline P=\max\{M-7/6,(M-1)/6\},\qquad p_{\rm trial}=5/6-a.
\]
The trial changes the expected discounted put at rate $(M-1)/2-2\underline P$, peaking at $1/30$ when $M=6/5$. The drift is nonpositive outside $[1,2]$ and after either report. At $a=4/5-\varepsilon$ the gain can be positive but never covers the slack $1/30+\varepsilon$. At $a=4/5+\varepsilon$ the peak exceeds the slack. At $a=4/5$ both efficient and inefficient optima exist at $M=6/5$.

\section{Verification of Assumption~\ref{ass:standing}}\label{app:scope}

This section states the setting of Section~\ref{sec:model} and the conditions of Assumption~\ref{ass:standing} formally, and verifies them for the examples. Owners, debt and creditors are as in Section~\ref{sec:model}.

\paragraph*{Fees and admissibility.}
Effective fees $d$ are given by \eqref{eq:effective}. Activities with $d(i,j)=d(j,i)=0$ form a free class. Fractional nonanticipating operation is allowed within the installed class; class changes are impulses charged at $d$, made as finite cascades that end with an operating or stopping decision. Positive-cost impulses cannot accumulate in finite time and have finite expected discounted cost, and zero-cost moves between free classes have no directed cycle.

\paragraph*{Clock technologies.}
Fix $\tht\in[0,1]^N$ and initially observed information $x$, including all initial states $Z_i(0)$. Conditional on $x$, $\mathbb P_x$ is a joint law of local c\`adl\`ag histories $Z_1,\ldots,Z_N$ on a product of Polish path spaces. Each marginal satisfies the Markov and measurability conditions of Assumption~\ref{ass:standing}, with continuous flow $g_i(Z_i)$. The joint law need not factorize. The class $\mathcal C_{\rm dep}(\tht)$ consists of these technologies subject to \eqref{eq:I}, \eqref{eq:RC} and \eqref{eq:CC} below, and to \eqref{eq:QL} when there is no cross-learning; its subclass $\mathcal C_{\rm ind}(\tht)$ consists of those whose full local histories are independent under each $\mathbb P_x$. Observed common factors are allowed; an unobserved common quality generally violates independence. Assume
\begin{equation}\label{eq:I}
 \E_x\int_0^\infty e^{-rt}\sum_{i=1}^N
             \sup_{0\le u\le t}|g_i(Z_i(u))|\,dt<\infty .
 \tag{I}
\end{equation}
Flows may be signed and unbounded; finite-state chains, diffusions and finite-activity jump diffusions with this regularity are included. Under allocation $a$, local clocks and observed states are
\begin{equation}\label{eq:clock}
 A_i(t)=\int_0^t[\theta_i+(1-\theta_i)a_i(s)]\,ds,
 \qquad X_i(t)=Z_i(A_i(t)),
\end{equation}
and local transitions are observed as their clocks run.

\paragraph*{Information.}
Let $\mathcal N_x$ contain the subsets of null sets of the completed joint law, and put $\F_i^0(u)=\sigma(Z_i(v):v\le u)$, $\F(s)=\bigvee_i\F_i^0(s_i)\vee\sigma(\mathcal N_x)$ and $\F_i(u)=\F_i^0(u)\vee\sigma(\mathcal N_x)$, with $\F(\infty)=\bigvee_i\F_i^0(\infty)\vee\sigma(\mathcal N_x)$. Assume
\begin{equation}\label{eq:RC}
              \F(s)=\bigcap_{n\ge1}\F(s+n^{-1}\one)
              \tag{RC}
\end{equation}
and, when there is no cross-learning, that every rested project $i$ satisfies
\begin{equation}\label{eq:QL}
 \inf_z g_i(z)>-\infty,\qquad
 \F_i(\tau-)=\F_i(\tau)\ \text{for every predictable time $\tau$ of $(\F_i(u))_{u\ge0}$}.
 \tag{QL}
\end{equation}
These are the hypotheses on rewards and histories of the retirement theorem and the product formula of El Karoui and Karatzas (1997) used in Appendix~\ref{app:rested}. Projects with finitely many states and finite rates, and the business and the trial, satisfy \eqref{eq:QL}; a project that reveals news at a fixed local age does not. For independent histories, each strong Markov for its usual augmented filtration, \eqref{eq:RC} follows from these marginal filtrations and the common completion: the Markov property identifies the usual marginal field with $\F_i(t)$ up to null sets, conditional expectations of products of local variables factor, and backward martingale convergence and a monotone-class argument give \eqref{eq:RC}. For the rested firm with shared news of Appendix~\ref{sec:cross} it is verified in Supplement~\ref{app:witness-proofs}.

Vector inequalities are coordinatewise, and $u<v$ means strict inequality in every coordinate. A \emph{stopping point} is a random vector $S$ of local times with $\{S\le s\}\in\F(s)$ for every $s\in\R_+^N$, and $\F(S)$ is the set of events $B\in\F(\infty)$ with $B\cap\{S\le s\}\in\F(s)$ for every $s$. Every $A(t)$ is a stopping point, and calendar information is $\G_t=\F(A(t))$. Effort processes are $\G$-progressive, impulse dates and default are $\G$-stopping times, destinations and cascades are measurable at the impulse date, and independent randomization uses a seed independent of the local histories, adjoined to every field. At the rested endpoint $\sum_iA_i(t)=t$. An allocation is admissible on the whole half-line, and a pre-default allocation may be followed by any continuation admissible for its record. Under \eqref{eq:RC} the calendar filtration is right-continuous: if $B\in\bigcap_n\G_{t+1/n}$ then, for every $\varepsilon>0$, continuity of $A$ gives
\[
 B\cap\{A(t)\le s\}=\bigcup_n\bigl(B\cap\{A(t+1/n)\le s+\varepsilon\one\}\cap\{A(t)\le s\}\bigr)\in\F(s+\varepsilon\one),
\]
so $B\in\F(A(t))$.

\paragraph*{Continuation.}
Fix an admissible policy $\pi$ and a $\G^\pi$-stopping time $T$. Let $\mathcal E(\pi,T)$ consist of the admissible pairs $(\pi',\tau)$ with $\tau\ge T$ that agree with $\pi$ through $T$: the same clocks, efforts, impulses, receipts and inherited state and activity. A new cascade at $T$ belongs to the continuation and is charged there once. Since the clocks agree before $T$, $T$ remains a stopping time under every extension. With $R_{T,\tau}^{\pi'}$ the discounted receipts after $T$, in time-zero units, require for each $m\ge0$
\begin{equation}\label{eq:CC}
 \sup_{(\pi',\tau)\in\mathcal E(\pi,T)}
     \E\bigl[R_{T,\tau}^{\pi'}+e^{-r\tau}m\bigr]
       =\E\bigl[e^{-rT}W_m(X_T,I_T)\bigr],
       \tag{CC}
\end{equation}
with continuation terms equal to zero on $\{T=\infty\}$. Here $W_m$ is a measurable version of the value at the inherited record: the local states and installed activity for independent Markov histories and, with dependence, also beliefs and, when needed, the observed history and clock vector. Approximating the supremum suffices for the accounting argument. Lemma~\ref{lem:witnessCC} proves \eqref{eq:CC} for finite controlled Markov firms, which include every firm with independent finite-state projects and the shared-news firms of Appendix~\ref{sec:cross} and Supplement~\ref{app:idle-more}, and Lemma~\ref{lem:exampleCC} below proves it for the business and the trial. With exogenous opportunities and free switching, current-flow maximization followed by a Snell envelope gives the continuation values directly.

\paragraph*{Exogenous opportunities.}
This is the setting defined after Assumption~\ref{ass:standing}: on a fixed usual filtered probability space, the joint opportunity and observation process does not depend on the allocation, the flows $g_i(t)$ are progressive, and \eqref{eq:exoint} holds. No Markov or independence assumption is needed. At $\tht=\one$ every dependent clock technology is of this kind, with $A_i(t)=t$ and observation filtration $\F(t\one)$, and \eqref{eq:I} implies \eqref{eq:exoint}.

\paragraph*{No cross-learning.}
Put $\mathcal H_i=\sigma(Z_i(u):u\ge0)$. There is no cross-learning if $\E_x[\xi\mid\F(s)]=\E_x\xi$ for every $i$, every deterministic $s$ with $s_i=0$, and every bounded $\mathcal H_i$-measurable $\xi$: observing other projects does not change the forecast of a project not yet observed.

\begin{proposition}[No cross-learning and conditional independence]\label{prop:ncl}
For the canonical fields above, there is no cross-learning if and only if the full local histories are independent under $\mathbb P_x$, and if and only if $\E_x[\xi\mid\F(s)]=\E_x[\xi\mid\F_i^0(s_i)\vee\sigma(\mathcal N_x)]$ for all $i$, $s\in\R_+^N$ and bounded $\xi\in\mathcal H_i$. The no-cross-learning class is therefore $\mathcal C_{\rm ind}$.
\end{proposition}
\begin{proof}
Fix $i$, let $s_i=0$ and let the other coordinates of $s$ increase to infinity. Upward martingale convergence gives $\E_x[\xi\mid\bigvee_{j\ne i}\mathcal H_j]=\E_x\xi$, so $\mathcal H_i$ is independent of the other histories; conditioning successively for $i=1,\ldots,N-1$ gives $\E_x\prod_i\xi_i=\prod_i\E_x\xi_i$. Conversely, independence gives the second characterization, first for products of local events and then by a monotone-class argument; at $s_i=0$ its right side is $\E_x\xi$.
\end{proof}

\paragraph*{The business.}
Bounded-flow belief and breakthrough processes satisfy \eqref{eq:I}. For the business, at an independent exponential time of rate $r$ the running maximum of the cash flow has tail $(x/y)^\xi$ for $y\ge x$, with $\xi$ from \eqref{eq:chi}, so that $\E_x\int_0^\infty e^{-rt}\sup_{u\le t}Z(u)\,dt=\chi x/r$; for $\sigma=0$ the integral is $x/(r-\mu^+)$. Net flows that grow at most linearly in the cash flow therefore satisfy \eqref{eq:I}.

\begin{lemma}[Information at a cut]\label{lem:cut}
Let $C$ and $D$ be finite stopping points.
\begin{enumerate}
\item[(a)] If $B\in\F(D)$, then $B\cap\{D\le C\}\in\F(C)$; in particular $\F(D)\subseteq\F(C)$ if $D\le C$.
\item[(b)] If $U$ is a finite calendar stopping time of an admissible allocation $A$ with $\sum_iA_i(t)=t$, then $A(U)$ is a stopping point and $\G_U=\F(A(U))$.
\end{enumerate}
\end{lemma}
\begin{proof}
(a) Round $C$ up coordinatewise to dyadic corners $C_n\downarrow C$. These are countably valued stopping points, at which the claim follows by partitioning on their values. If $B'\in\bigcap_n\F(C_n)$ and $v$ is deterministic, then $B'\cap\{C\le v\}=\{C\le v\}\cap\bigcup_n\bigl(B'\cap\{C_n\le v+\delta\one\}\bigr)\in\F(v+\delta\one)$ for every $\delta>0$, so \eqref{eq:RC} gives $\bigcap_n\F(C_n)=\F(C)$. The decreasing limit of $B\cap\{D\le C_n\}$ proves (a).

(b) Let $v$ be a strictly positive corner. Since $A$ is continuous and nondecreasing, $A(U)<v$ exactly when $U\le q$ and $A(q)<v$ for some rational $q$. So, for $B\in\G_U$,
\[
 B\cap\{A(U)<v\}=\bigcup_{q\in\mathbb Q_+}\bigl(B\cap\{U\le q\}\bigr)\cap\{A(q)<v\}\in\F(v),
\]
because $B\cap\{U\le q\}\in\F(A(q))$. Decreasing $v+\delta\one$ to $v$ and \eqref{eq:RC} give $B\cap\{A(U)\le v\}\in\F(v)$. With $B=\Omega$ this shows that $A(U)$ is a stopping point, and in general that $\G_U\subseteq\F(A(U))$. Conversely, the clock identity gives $\{U\le t\}=\{A(U)\le A(t)\}$, so (a) gives $\F(A(U))\subseteq\G_U$.
\end{proof}

\begin{lemma}[Restart at a stopping point]\label{lem:restart}
Let the local paths be independent strong Markov processes, conditional on the initial public information, and let $K^i_y$ be the path law of project $i$ started at its sufficient state $y$. Let $C$ be a finite stopping point of the rectangular fields enlarged by the decision seed, and let $Y(C)=(Z_i(C_i))_i$. Then $C$ and $Y(C)$ are $\F(C)$-measurable and, for every bounded Borel function $\Phi$ of the residual paths,
\[
 \E\!\left[\Phi\bigl((Z_i(C_i+\cdot))_i\bigr)\mid\F(C)\right]
       =\left(\bigotimes_i K^i_{Z_i(C_i)}\right)\Phi .
\]
\end{lemma}
\begin{proof}[Proof of Lemma~\ref{lem:restart}]
Work with the independent strong Markov local paths of Supplement~\ref{app:scope}, conditional on the initial public information, and adjoin the decision seed to the rectangular fields. For each $i$ let $\mathcal K^i_t$ be the completed field generated by the local past of $i$ through $t$, all the other projects' full paths and the seed. For $D\in\F(C)$,
\[
 D\cap\{C_i\le t\}
 =\bigcup_{n\ge1}
     D\cap\{C_i\le t,\ C_j\le n\ \hbox{for all }j\ne i\}
 \ \in\mathcal K^i_t ,
\]
so $C_i$ is a $\mathcal K^i$-stopping time and $\F(C)\subseteq\mathcal K^i_{C_i}$. The vector $C$ is $\F(C)$-measurable by the stopped-field definition, and so is $Y(C)$, by upper dyadic rounding, right-continuity of the paths and \eqref{eq:RC}.

For a bounded Borel path test $\phi_i$, $\E[\phi_i(Z_i(C_i+\cdot))\mid\mathcal K^i_{C_i}]=K^i_{Z_i(C_i)}\phi_i$. To see this, take sections in the other paths and the seed: for almost every section, $C_i$ is a stopping time of the usual local filtration and a bounded variable in $\mathcal K^i_{C_i}$ is measurable at it, as is checked at rational times and rational levels using Fubini for the common completion and right-continuity for the other times. Apply the local strong Markov property on each section and integrate using independence. For $j\ne i$ the path $Z_j(C_j+\cdot)$ is $\mathcal K^i_{C_i}$-measurable, since $C_j$ is known there and the whole path of $j$ was adjoined. Test against $D\in\F(C)$ and replace one factor at a time in a product of bounded residual-path tests; each replacement $K^i_{Z_i(C_i)}\phi_i$ is $\F(C)$-measurable, and a monotone-class argument gives the identity for bounded Borel $\Phi$.
\end{proof}

\begin{lemma}[Continuation for the business and the trial]\label{lem:exampleCC}
For the independent rested business and trial of Example~\ref{sec:example}, with $\mu<r$, a finite success rate and any finite nonnegative effective fees $d$, condition~\eqref{eq:CC} holds for every $m\ge0$, with a value that is Borel in the local states and the installed label. The same holds if after the cut only some of the projects may be operated, even if both were available before it; both labels may still be used for installation and transit, and if no project may be operated the firm retires at once.
\end{lemma}
\begin{proof}
Fix $m\ge0$, let $J$ be the nonempty set of projects that may be operated after the cut (if it is empty the firm retires at once), and write $Y(s)=(Z_i(s_i))_i$ for the local states at a corner $s$; the trial's state is its success indicator and belief. Put $S=A(T)$, so that $\G_T=\F(S)$ by Lemma~\ref{lem:cut}; a cut at an infinite $T$ is handled on $\{T\le b\}$ with $b\uparrow\infty$.

\emph{Residual law.} By Lemma~\ref{lem:restart}, at a finite stopping point $C$ the residual paths $(Z_i(C_i+\cdot))_i$ have, given $\F(C)$, the product law $K_{Y(C)}$ of the local laws started at $Y(C)$. For a bounded continuous function $\Phi$ of the paths at finitely many local times, $y\mapsto K_y\Phi$ is continuous: the business path is its initial cash flow times a common geometric Brownian multiplier, and an unfinished trial with belief $p$ has no success through local time $u$ with probability $1-p+pe^{-\lambda u}$ and then belief $pe^{-\lambda u}/(1-p+pe^{-\lambda u})$, both continuous on $[0,1]$.

\emph{Grid values.} If switching is free, an action holds an effort vector $a\in\Delta_J$ for one step, with no fee and the label unchanged. If some fee is positive, the free classes are singletons and an action holds a project $j\in J$ for one step, after a cascade from the installed label $k$; then $a=e_j$, the fee is $d(k,a)=d(k,j)$ and the new label is $k_a=j$. For $h=2^{-n}$ let $f^h_0=m$ and
\[
\begin{split}
 f^h_{q+1}(y,k)=\max\Bigl\{m,\ \max_a\Bigl[&-d(k,a)+\E_y\Bigl\{\int_0^he^{-rv}\sum_ia_ig_i(Z_i(a_iv))\,dv\\
 &+e^{-rh}f^h_q(Y(ha),k_a)\Bigr\}\Bigr]\Bigr\}.
\end{split}
\]
By induction each $f^h_q(\cdot,k)$ is continuous with at most linear growth in the business cash flow: the residual law is continuous, the actions form a compact set, the trial's flows are bounded, and on compact sets of initial cash flows an integrable multiple of one plus the running maximum of a unit geometric Brownian motion over a step dominates the integrands. Choosing at each grid date the first action, among retirement and rational actions, within $\delta/(q+1)$ of the maximum gives Borel decisions that attain $f^h_q$ within $\delta$. Refinement and the option to retire early make $F_n=f^{2^{-n}}_{n2^n}$ increase to $w=\sup_{n,q}f^{2^{-n}}_q$, which is therefore Borel and lower semicontinuous, with $m\le w\le m+x/(r-\mu)+\max(0,b)/r$, omitting the business term if the business may not be operated.

\emph{Lower bound.} Put $D_0=S$ and $D_{j+1}=D_j+ha_j$, with $a_j$ chosen $\F(D_j)$-measurably; each $D_j$ is a stopping point, since $\{D_j+ha_j\le v\}$ is an $\F(D_j)$-event contained in $\{D_j\le v\}$. Keep the old clocks through $T$ and set the clocks equal to $D_j+(t-T-jh)a_j$ on $\{T+jh\le t<T+(j+1)h\}$, an event known, with that value, in $\F(D_j)$ because $T=\sum_iS_i$. Make each chosen cascade at its grid date, charged once after the cut, and after retirement run a fixed project of $J$, entering it if necessary. Every new clock vector is then a stopping point, the efforts are progressive, the grid retirement date is a stopping time, and the record before $T$ and the stopping time $T$ are unchanged, so this is an admissible extension of the prefix, implemented on the inherited local paths. By the residual law at the successive corners, its conditional return in date-$T$ units is the grid value of its decisions. Choose at $T$ the first $n$ with $F_n(X_T,I_T)>w(X_T,I_T)-\varepsilon/2$, an $\F(S)$-measurable choice, and paste on this countable partition the corresponding grid decisions, chosen within $\delta=\varepsilon/2$ (exactly, if some fee is positive, since the actions are then finite). Their conditional return is then at least $F_n-\varepsilon/2>w-\varepsilon$, and their expected discounted fees are finite, because the conditional net payoff is at least $m-\varepsilon/2$ while gross receipts and the terminal payment have the integrable envelope \eqref{eq:I}. So the supremum in \eqref{eq:CC} is at least $\E[e^{-rT}w(X_T,I_T)]-\varepsilon$.

\emph{Upper bound with free switching.} Take an admissible extension with clocks $A'$ and retirement date $\tau\ge T$, and put $D(v)=A'(T+v)-S$ and $\sigma=\tau-T$. Fix an integer $L>0$, $h=2^{-n}$, $K=L/h$ and $j^*=\lceil(\sigma\wedge L)/h\rceil$. A comparison grid policy first works each project of $J$ for $h$, reaching $C_0=S+h\one_J$; at $C_j=A'(T+jh)+h\one_J$ it retires if $j=j^*$ and otherwise holds $b_j=[A'(T+(j+1)h)-A'(T+jh)]/h\in\Delta_J$ for one step, reaching $C_{j+1}$. Both corners that define $b_j$ lie below $C_j$, so $b_j$ and $\{j^*\le j\}$ are $\F(C_j)$-measurable by Lemma~\ref{lem:cut}; the comparison policy is a grid policy, with conditional return at most $f^h_{K+N}(Y(S),I_T)$. Step by step, the Lipschitz bound on $D$ shows that its clocks measured from $S$ stay within $(N+1)h$ of $D(\cdot\wedge\sigma\wedge L)$ and that it retires within $(N+1)h$ of $T+\sigma\wedge L$. Cumulative undiscounted receipts along relative clocks $d_i(v)$ are $\sum_i\int_0^{d_i(v)}g_i(Z_i(S_i+u))\,du$, also with fractional effort, so integration by parts against $re^{-rv}dv$ shows that the discounted receipts of the two policies differ by at most $(N+1)hB_L$, with $B_L=\sum_i\sup_{u\le L+N+1}|g_i(Z_i(S_i+u))|$, and their terminal payments by at most $rm(N+1)h$. The residual law makes $\E[B_L\mid\F(S)]$ finite. Let $h\downarrow0$ and then $L\uparrow\infty$, bounding the tail by \eqref{eq:I} under $K_{Y(S)}$ and the terminal error by $me^{-rL}$. This gives
\begin{equation}\label{eq:CCupper}
 \E\bigl[R_{T,\tau}^{\pi'}+e^{-r\tau}m\bigm|\G_T\bigr]\le e^{-rT}w(X_T,I_T).
\end{equation}

\emph{Upper bound with a positive fee.} The recursion gives $w(y,k)\ge w(y,l)-d(k,l)$. Holding $j\in J$ for a dyadic time $v$ on a fine grid and then following the decisions for $F_n$ gives $w(y,j)\ge\E_y[\int_0^ve^{-rs}g_j(Y^j_s)\,ds+e^{-rv}w(Y^j_v,j)]$, where $Y^j_s$ is the state after running $j$ alone for $s$. An extension is a sequence of spells on single projects separated by cascades. For a spell that starts at a finite date $U$ at corner $C=A'(U)$ with label $j$ and lasts $\rho$, the fields $\mathcal H_v=\F(C+ve_j)$ are well defined and $\rho$ is an $\mathcal H$-stopping time, by Lemma~\ref{lem:cut}. By the residual law and the holding inequality,
\[
 Z_v=\int_0^ve^{-rs}g_j\bigl(Y(C+se_j)\bigr)\,ds+e^{-rv}w\bigl(Y(C+ve_j),j\bigr)
\]
is an $\mathcal H$-supermartingale on dyadic grids. Sample it at upper dyadic roundings of $\rho\wedge L$. Right-continuity of the paths, lower semicontinuity of $w$, $w\ge0$ and flows bounded below give, by conditional Fatou, $\E[Z_{\rho\wedge L}\mid\F(C)]\le Z_0$. Chain these inequalities over spells, with $w(y,k)\ge w(y,l)-d(k,l)$ at each cascade and $w\ge m$ at retirement: first cap the horizon and the number of label changes, which is finite on bounded intervals because every two successive changes include a positive fee, and then remove the caps using \eqref{eq:I}, finite discounted fees and discounting. This gives \eqref{eq:CCupper} again.

\emph{Conclusion.} At $T=0$ the two bounds give $W_m=w$, which is Borel; at a general cut they give \eqref{eq:CC}, with the supremum attained within any $\varepsilon$. When only the projects of $J$ may be operated, the same arguments advance only their coordinates after the cut.
\end{proof}

\section{Three small firms}\label{app:three-firms}

Each firm shows one of the three ways in which the product formula \eqref{eq:mainproduct} fails; the discount rate is $r=1$. The first and the third reappear in Appendix~\ref{app:converse}; the second has independent finite-state projects, and Lemma~\ref{lem:witnessCC} covers all three.

\paragraph*{A return fee.} A safe business pays 1 forever. Entering a rested trial is free; returning costs 1. The trial pays $45/32$ until a rate-one resolution, then pays $15/16$ or zero with equal probability. At coupon $7/8$ the productive firm keeps the business, whereas equity enters the trial and defaults after the unfavorable outcome, when returning costs the entire value of the business and creditors recover zero. The values are $V=1$, $S=9/32$, $B=21/32$, and $\alpha=1/16$; this is the first firm of Appendix~\ref{sec:converse} with $\Lambda=1$ and $d(i,j)=0$.

\paragraph*{An idle project that changes.} Switching is free. A business pays $1/2$ until an independent rate-one crash ends it; its clock runs on calendar time. A pilot also pays $1/2$ until it resolves at rate one while worked, and then pays $1$ forever with probability $1/5$ and zero otherwise; while idle, its clock runs at speed $1-\varepsilon$. At coupon $1/4$ the productive firm runs the business first and equity runs the pilot first. A failed pilot and a crashed business end the firm, and testing the pilot while the business still runs brings that end forward and saves shareholders coupons, whereas the productive firm prefers to keep the untested pilot for after the crash. Before the first event, running the pilot lowers production at rate $\varepsilon/[20(3-\varepsilon)]$ and raises the value of the option to default at the same rate, and every equity optimum loses $\alpha=\varepsilon/[60(3-\varepsilon)]$, which is $\varepsilon/(75-24\varepsilon)$ of productive value. At $\varepsilon=1$ the pilot is rested, a clock vector excluded by Theorem~\ref{thm:converse}; as $\varepsilon\to0$ every clock runs on calendar time and the loss vanishes.

\paragraph*{Shared news.} This is the firm of Appendix~\ref{sec:cross}. Switching is free and both projects are rested. A fast project pays $7/5$ until it reports, at rate 2 while worked, and a slow project pays $2$ until it reports, at rate 1. They share one quality, good or bad with equal probability, and the first report reveals it; a project that has reported pays 4 forever if good and nothing if bad. At coupon $11/5$ shareholders default after bad news whichever project reports it, and they start with the slow project, whose failure leaves creditors the fast project, which is worth less unfinished; the productive firm starts with the fast project. Starting slow costs $1/60$ in production, or $1/128$ of productive value. The option to default is worth $5/12$ at the start, and under the slow start its expected discounted value at exercise is $13/30$; the difference is the production lost.

\section{Continuation and filtrations in Appendix~\ref{app:converse}}\label{app:witness-proofs}

\begin{proof}[Proof of Lemma~\ref{lem:extension}]
Fix $t$ and put $U=\sigma\wedge t$, $C=A(U)$. The first half of
the proof of Lemma~\ref{lem:cut}(b) uses only continuity, monotonicity
and \eqref{eq:RC}, so $C$ is a stopping point and $\G_U\subseteq\F(C)$
at any idle speeds. Thus $U$, $\{\sigma\le t\}$ and, on that event,
the cascade and $k$ are known at $C$. Hence $\overline A(t)$ is
$\F(C)$-measurable and dominates $C$. Its lower rectangle events
$\{\overline A(t)\le s\}$ belong to $\F(C)$ inside $\{C\le s\}$,
hence to $\F(s)$. The new calendar field therefore contains $\G_U$,
preserving the prefix, stopping time and cut decisions. A feasible
cascade changes only the installation and is charged once.
\end{proof}

\begin{proof}[Proof of Lemmas~\ref{lem:posterior} and~\ref{lem:witnessCC}(a)]
Treat independent finite chains and the exponential reports of
Appendix~\ref{sec:cross} and Supplement~\ref{app:idle-more} together.
In the report models also consider the enlargement revealing all
qualities initially. In either filtration \eqref{eq:RC} holds. Off the
event of a jump in some $(s_i,s_i+\varepsilon]$, the fields at $s$
and $s+\varepsilon\one$ have identical traces, since each added path
segment is constant. That event has probability tending to zero, so
every event in the intersection is approximable in probability by
events of the completed field at $s$.

For any bounded field $P(s)=\E[\xi\mid\F(s)]$ right-continuous from
above and any finite stopping point $C$,
\begin{equation}\label{eq:closedfield}
 P(C)=\E[\xi\mid\F(C)].
\end{equation}
Indeed, partition on upper dyadic roundings $C_n\downarrow C$ and use
reverse martingale convergence with $\bigcap_n\F(C_n)=\F(C)$ as in
Lemma~\ref{lem:cut}(a).

Use the enlargement for reports. Conditional on initial information
the chains are independent. For a local transition $u\to v$ in
project $i$, subtract from its count the rate $q_i(u,v)$ times
occupation of $u$, stopping both at local horizon $L$ and the chain's
$K$th jump. This bounded martingale and products of two such
martingales on distinct projects are conditional expectations of
their terminal values by independence. Thus \eqref{eq:closedfield}
at $A(t)$ gives calendar martingales. For distinct projects integration by parts makes the sum of simultaneous jump products a nonnegative local martingale (compensators are continuous)
starting at zero, hence vanishes. Removing the stops gives intensity
$q_i(u,v)\gamma_i$ while in $u$, where $\gamma_i=\theta_i+(1-\theta_i)a_i$
has a predictable version almost everywhere by left clock differences.
Rates are bounded, so compensated counts are true martingales.

At deterministic corners a quality's posterior depends only on
reported marks, since waiting times are independent of qualities.
By \eqref{eq:closedfield} in the original fields this also holds at
$A(t)$. Thus projecting the marked compensators back replaces the
good indicator by its posterior $p_{i,-}$ (the left limit agrees
almost everywhere), giving pending intensities
$\lambda_i\gamma_i(p_{i,-},1-p_{i,-})$. For the common bit the
posterior is $1/2$ until revelation and $Q$ thereafter.
Restricting each count to a given pre-jump joint state now gives the
required transition rates, linear in effort shares.
\end{proof}

\begin{proof}[Proof of Lemma~\ref{lem:witnessCC}(b)]
Let $J$ be the allowed operating labels and take $\Lambda>0$ at
least every exit rate. For $w_j=w(\cdot,j)$ put
\[
 H_jw=\frac{g_j+\Lambda w_j+Q^jw_j}{r+\Lambda},\qquad
 (\mathcal T w)(x,k)=\max\{m,\max_{j\in J}[H_jw(x)-d(k,j)]\}.
\]
If $J$ is empty retire immediately. Otherwise $\mathcal T$ contracts
by $\Lambda/(r+\Lambda)$ since $I+Q^j/\Lambda$ is stochastic.
Its fixed point dominates $m$ and satisfies
$w_k\ge w_\ell-d(k,\ell)$ by the triangle inequality, hence is constant
within free classes. Thus $w_j\ge H_jw$ gives every operating inequality,
including mixtures. Above $m$, a maximizing $j$ gives
$w_k=H_jw-d(k,j)\le w_j-d(k,j)\le w_k$ at that state. Hence a shortest
cascade to $j$ and operation until the next state change both bind.
Repeat at each change, retiring at contact.

From any cut $T$, Lemma~\ref{lem:extension} makes this selector
admissible through the $n$th subsequent jump $\sigma_n$ (infinite if $T=\infty$) by holding
the last label thereafter, also extending after retirement. These
truncations agree before $\sigma_n$ and
$\mathbb P(\sigma_n\le t)\le\Lambda t/n$ by the count compensator.
Thus the full clocks are stopping points by taking the union of the
truncated rectangle events intersected with $\{\sigma_n>t\}$,
known at $t$ under each truncation. Expected discounted fees in
cut units are at most $\bar d(1+\Lambda/r)$ by the same compensator.

For every extension, discounted Dynkin's formula and the impulse
inequalities bound its conditional payoff in cut units by
$w(X_T,I_T)$ on $\{T<\infty\}$, with equality for the selector.
Bounded values and flows and integrable discounted fees justify
stopping and passage to infinity. Taking $T=0$ identifies $w=W_m$,
and general $T$ gives \eqref{eq:CC}.
\end{proof}

\section{Switching fees: sharpness and finite states}\label{app:fee-constants}

\subsection{The number of projects}\label{app:fee-number}

Even with a common fee, the coefficient $N$ in Theorem~\ref{thm:fees} is sharp.

\begin{proposition}[The number of projects]
For every $N\ge2$ and every rational $0<\delta<1$, there is an independent rested finite-state firm with rational primitives, a common unit fee, and positive initial equity in which an equity optimum has
\[
        \Pi_{M-}=z\delta^{N-1},\qquad
        \alpha=z\sum_{j=0}^{N-1}\delta^j .
\]
A perturbation of the flows of size $\varepsilon$ makes every equity optimum lose within $2(2N+1)\varepsilon$ of this.
\end{proposition}

\begin{proof}
Set $r=1$ and charge one for every change of project. There are $N-1$ ordinary projects and one last project, all initially in their high state, with an ordinary project installed. A high state pays $c+1+\lambda_H$ and lasts for an independent exponential amount of operating time of rate $\lambda_H$; write $\beta=\lambda_H/(1+\lambda_H)$. An ordinary project then pays $c$ until a second independent exponential time, of rate $\lambda_L=\delta/(1-\delta)$, and zero thereafter; the last project instead pays $b=2$ forever. Take $c=b+3/(1-\delta)$. All rates and flows are rational when $\lambda_H$ and $\delta$ are.

The equity surplus is one when the installed project is high and zero otherwise. A high spell earns exactly one above the coupon in expectation and entry into a fresh high state costs one, so this surplus satisfies every impulse inequality. While an installed high project runs, its continuing equation holds with equality; a coupon-paying spell has zero net flow, and either absorbing flow is below the coupon. The policy that runs each high state to its end, starting with the installed project and ending with the last project, and then defaults attains these inequalities. So initial equity is one and $z=\beta^N$. For $m<c$ close enough to $c$, an ordinary project worked alone continues through both its high and its coupon-paying state, and the last project only through its high state, so $\Pi_{M-}=\beta^N\delta^{N-1}$.

For the productive optimum, let $p(s)$ be the product of the hitting discounts of all remaining transient spells, including the coupon-paying ones, and let $S(s,k)$ be the equity surplus. Then $F(s,k)=c+S(s,k)+(b-c)p(s)$ is an upper bound: discounted $p$ is harmonic while a transient state is worked, so the continuing inequalities follow from those for $S$ after adding back the coupon; in an absorbing state the flow is at most $b\le F$; and the impulse inequalities are those for $S$. It is attained by finishing both spells of each ordinary project in one visit, then entering the last project and keeping it, so $V_d(s_0,k_0)=c+1+(b-c)\beta^N\delta^{N-1}$.

At equity's default the installed project pays $b$ and all $q=N-1$ ordinary projects still have their coupon-paying spell. Creditors visit all $q$ and return to the installed project. Put $L_0=b-1$, the value with a dead project installed and no spells left, and $L_q=-1+c(1-\delta)+\delta L_{q-1}$. For $q\ge1$, $L_q$ is the value from a dead project or the project paying $b$ with $q$ spells left, and $L_q+1$ the value with one of them installed; $L_1=b+2-\delta>b$, the recursion makes $L_q$ increasing, and these values satisfy the continuing, switching and abandonment inequalities. The creditor recovery is therefore $L_q=c+(b-c)\delta^q-\sum_{j=0}^{q}\delta^j$, and the completed productive value of equity's policy is $c+1+z(L_q-c)$. Subtraction gives the asserted loss.

To make every equity optimum lose, raise the expected surplus of each ordinary high spell by $\varepsilon/(1+\lambda_H)$ and of the last project's high spell by $\varepsilon/[2(1+\lambda_H)]$, by raising their flows by $1+\lambda_H$ times these amounts, and lower each coupon-paying flow to $c-\varepsilon/[2(1+\lambda_H)]$. Equity then strictly leaves every exhausted high state while a high state remains, strictly defaults once all have ended, and among untouched projects takes the larger high surplus first, since two successive high spells with surpluses $a,a'$ net of entry yield $a+\beta a'$ or $a'+\beta a$; the installed ordinary high also saves its entry fee. In each unchanged state the exponential Bellman equation permits waiting until the next jump or acting at once, and the strict comparisons exclude premature switches and delays, so every equity optimum follows the order above, up to the order of identical ordinary projects. Under any policy expected productive receipts change by at most $(2N+1)\varepsilon$: each high spell contributes at most $2\varepsilon$, even with interruptions, by discounting on its own clock, and the flow reduction at most $\varepsilon$. The same holds after optimizing, for the initial productive firm and for the completed policy, so the loss of every equity optimum is within $2(2N+1)\varepsilon$ of $z\sum_{j<N}\delta^j$. As $\delta\uparrow1$ and $\varepsilon\downarrow0$, $\alpha/(\bar dz)$ tends to $N$, proving sharpness. The projects are independent finite-state chains, so Lemma~\ref{lem:witnessCC} gives \eqref{eq:CC} for these firms.
\end{proof}

\subsection{Arbitrary fees and a finite-state bound}\label{app:fee-finite}

\begin{lemma}[Fees and the option to default]\label{lem:fees}
Let projects be independent and rested under Assumption~\ref{ass:standing}, with arbitrary effective fees $d$. Fees do not lower the value of the option to default, and every policy and default time satisfy
\[
 \alpha^{\pi,T}\le q^{\pi,T}+\E\bigl[e^{-rT}\Delta_d(X_T,I_T)\bigr],
\]
where $\Delta_d(s,k)$ is the productive value without fees in state $s$, less the productive value with fees in state $s$ with activity $k$ installed.
\end{lemma}

\begin{proof}
At retirement price $m$, use the original fees and flows net of $rm$. Let $\tau_i$ be the first local zero of the resulting stand-alone grid surplus and put $H=\sum_i\tau_i$. For any effective fees the grid retirement problem admits an optimum that never works beyond a project's first zero. Indeed, at zero one can exclude that project. Add its stand-alone surplus to the restricted value, keeping the installed label for access costs. This bounds unrestricted value by the step inequalities and shortcutting, with equality at zero. Repeat at each contact. With free switching, positive remaining surplus precludes stopping, so retirement is exactly at $H$. The grid optima exist by choosing maximizing actions in the recursion and using (I) at infinity. For either value, keeping an optimal plan fixed as the retirement payment varies gives a supporting line of slope equal to its expected retirement discount.

As $h\downarrow0$, these slopes converge at differentiability points by grid convergence and the secant inequalities. Thus $\E e^{-rH}\to\Pi_m$ almost everywhere by \eqref{eq:mainproduct}, and $W'_{d,m}\ge W'_{0,m}=\Pi_m$ there. Integrating gives $U_{d,M}\ge U_{0,M}$. Apply \eqref{eq:nodrift} without fees on the same clocks. Neither fee-free argument requires (CC). Since $M-V_0\le U_{0,M}$ at default, \eqref{eq:shortfall-objective} gives the claim even with $U_{d,M}-U_{0,M}$ subtracted on the right.
\end{proof}

Suppose every project has finitely many states and changes state at rate at most $\nu$ while it is worked. Without fees some productive optimum is stationary and changes project only when the state of the project in use changes. With fees, following that plan costs at most one fee at the start and one at each change of state, and changes of state arrive at rate at most $\nu$, so
\[
 \Delta_d(s,k)\le\bar d+\bar d\int_0^\infty e^{-rt}\nu\,dt=\bar d\Bigl(1+\frac\nu r\Bigr).
\]
By Lemma~\ref{lem:fees}, every equity optimum loses at most $\bar d(1+\nu/r)z$. No such count is available for a diffusion: the productive plan for a business and a trial without fees can switch infinitely often.

\section{Idle projects and shared news: examples}\label{app:idle-more}\label{app:idle-examples}

The notation is that of Appendix~\ref{app:idle}.

Let $r=\bar g=1$. Two unresolved projects $F$ and $S$ pay $f_F$ and $f_S$ and report at rates $2$ and $1$ on their own clocks; the reporting times are independent of each other and of the qualities. Each project is good with probability $1/2$, and the two qualities have correlation $\rho$. A project that has reported pays one if good and zero if bad. Project $F$ advances at speed $t$ while the firm works on $S$, and $S$ is rested. Write $y=(1-\rho)/2$ for the probability that the other project is good after a failure. For a retirement flow $h\le1$, equal to zero for the productive owner and to $c$ for shareholders (when $c>1$, shareholders default at once by Proposition~\ref{prop:idle}), put
\[
 u_i(h)=\frac{[f_i-h+\lambda_iy(1-h)]^+}{1+\lambda_i},\qquad n_i(h)=\tfrac12(1-h)+\tfrac12u_i(h),
\]
with $\lambda_F=2$ and $\lambda_S=1$. After a failure, working on the surviving project until it reports, or stopping, is worth $u_i(h)$; after a success the firm earns the largest flow. Conditioning on the first report, the values of starting with each project and then optimizing are
\[
 D_F(h)=\frac{f_F-h+2n_S(h)}3,\qquad D_S(h)=\frac{f_S-h+n_F(h)+2t\,n_S(h)}{2+2t}.
\]
Let $v_i=D_i(0)$ and $e_i=D_i(c)$. Before the first report the state does not change and each owner's Bellman residual is linear in the effort shares, so a strict ranking of the two starts covers adaptive switching and time sharing. After the first report no production is lost, since creditors continue where shareholders stop. Hence, whenever $v_F>v_S$ and $e_S>e_F>0$, every equity optimum starts with $S$ and loses $v_F-v_S$.

\emph{Continuation.} By Supplement~\ref{app:witness-proofs}, \eqref{eq:RC} holds and reports never coincide. While $i$ is pending its good and bad intensities are $\lambda_i\gamma_i(p_{i,-},1-p_{i,-})$, where $\gamma_F=a_F+ta_S$, $\gamma_S=a_S$ and $p_i=1/2,(1+\rho)/2,(1-\rho)/2$ according as the other project is pending, good or bad. Thus Lemma~\ref{lem:witnessCC}(b) gives \eqref{eq:CC} for every $t,\rho$. Flows are bounded and at $\rho=0$ the independent chains satisfy \eqref{eq:QL}.

\emph{Both frictions.} Let $f_F=4/5$, $f_S=38/45$ and $c=17/20$. The losses are
\[
\begin{array}{cccc}
 t & \rho & v_F-v_S & \text{loss}\\\hline
 0 & 0 & 1/540 & 0\\
 1/9 & 0 & 1/2160 & 1/2160\\
 0 & 1 & 1/540 & 1/540\\
 1/9 & 1 & 1/216 & 1/216
\end{array}
\]
In the first row $e_S-e_F=-1/540$, so shareholders also start with $F$. In the other rows $e_S-e_F$ equals $133/43200$, $1/720$ and $13/2400$.

\emph{Idle movement alone.} Let $\rho=0$, $f_F=7/8$, $f_S=29/32$ and $c=1/2$, and put $v=t/(1+t)$. Then $v_F-v_S=v/128$ and $e_S-e_F=5v/384$, so the loss is $t/[128(1+t)]$ for every $0<t\le1$, with $\eta=t$.

\emph{Shared news alone.} Let $t=0$, $\rho=u\in(0,1]$, $f_F=0$, $f_S=1/4-u/64$ and $c=1/2-u/8$. Then $v_F-v_S=u/192$, $e_F=u/12$ and $e_S=11u/128$, so the loss is $u/192$, while $\kappa=u/2$ and $d_r=u/6$. For the last value: until both projects have reported, the observed records have the same law under $P$ and $Q$. At the second report the probability that the second project is good is $(1+u)/2$ or $(1-u)/2$ under $P$, according as the first was good or bad, and $1/2$ under $Q$, a total-variation distance of $u/2$ in either case. For every rule, the distance between the two laws of the record at the independent date $\mathbf e$ is therefore $u/2$ times the probability that both projects report before $\mathbf e$. The clocks add up to calendar time, so both reports come no earlier than $\tau_F+\tau_S$, the sum of the reporting times on the projects' own clocks, and that probability is at most $\E[e^{-(\tau_F+\tau_S)}]=\tfrac23\cdot\tfrac12=\tfrac13$, with equality when the firm always works on a project that has not reported. Hence $d_r=u/6$.

\section{Refinancing}\label{app:principal}\label{app:refinancing}

Consider a classical bandit under Assumption~\ref{ass:standing}. A single bond with coupon $c$ and face $P$ is outstanding. At maturity shareholders may retain control only by issuing another bond on identical terms, paying the old face and covering the difference between face and new proceeds. They may surrender then or earlier, giving creditors the intact firm. Issue lengths are independent draws from a common positive distribution, independent of projects, with a fixed tenor known at issue or a random due date observed only on arrival. Competitive lenders quote expected discounted receipts in every public state before shareholders choose operations, including off the equilibrium path. We consider stationary Markov equilibria in operating state and loan phase, allowing time sharing, randomization and either choice at indifference. Values are expected discounted receipts with vanishing discounted remainders.

Let $D,E,F$ denote fresh proceeds, equity after distributing them and completed production conditional on issue, with $L=V-F$. On renewal, the maturing lender receives $P$ and shareholders receive $D+E-P$. On surrender the owners together receive $V$. Iterating cancels all future financing transfers, giving $D+E=F\in[0,V]$. At maturity equity receives
\begin{equation}\label{eq:rollacct}
 K=(F-P)^+=G-\Delta,\qquad G=(V-P)^+,\qquad\Delta=\min\{L,G\}.
\end{equation}
Renewal $I=1$ requires $F\ge P$, hence $IL\le\Delta$.

\emph{Every equilibrium.} In the notation of Appendix~\ref{app:maturity-bound}, let $d=d_H$ and $f=b-Y_H$. Take $m=b=c/r$ for any maturity law. For an exponential date of rate $\psi$ we can also take $m=(c+\psi P)/(r+\psi)$ and $b=P$. At equilibrium quotes the first-loan policy $\pi$ maximizes $\mathcal E_\pi-J_\pi(\Delta)$, where $\mathcal E_\pi$ is single-bond equity. Thus \eqref{eq:matcompare}, tight for the truncated consol policy $*$, gives
\[
\begin{aligned}
 L(x)&=\alpha^{\pi,T}+J_\pi(IL)\\
 &\le \mathcal E_*-\mathcal E_\pi+J_\pi(f+\Delta)-J_*(f)\\
 &\le J_\pi(f)-J_*(f)+J_*(\Delta)\le d\max\{P,m\}+J_*(\Delta).
\end{aligned}
\]
The final inequality uses the bounds on $Y_H$ from Appendix~\ref{app:maturity-bound}. The lower renewal value reduces current equity by $J_\pi(\Delta)$, enough to cover the entire loss after the first maturity.

Since $\Delta\le L$, iterate along the reference consol. At the $n$th possible maturity the expected discount is $d^n$ and \eqref{eq:CC} bounds the expected discounted remainder by the tail of \eqref{eq:I}. The dates diverge almost surely. Thus dominated convergence and summation give
\begin{equation}\label{eq:rollbound}
 L(x)\le d\max\{P,m\}/(1-d).
\end{equation}
On renewal $L\le V-P$ as well, giving $L\le dV$ if $c\le rP$. At fixed terms, fresh equity differs from consol equity at coupon $c$ by at most $\sup_\pi J_\pi(V)$ since both terminal continuations lie in $[0,V]$. For bounded values this difference is at most $d\sup V$. As $d\to0$ the first maturity tends to infinity in probability, so the same integrable tail bound makes this difference vanish. By \eqref{eq:rollbound}, $F\to V$ and debt prices converge to their consol values too.

\emph{Equal proceeds.} Take $r=1$ and two independent rested trials paying zero until a unit-rate report on own time. The report gives permanent flow $G_i$ with probability $q_i$ and zero otherwise, independently of timing. Set $(q_A,G_A)=(.2,6.1)$ and $(q_B,G_B)=(.8,2.25)$. All decimals are exact. Exploit any success, since even $q_A(G_A-G_B)=.77<G_B$. Lone values $a_i=q_iG_i/2$ are $.61,.90$. Starting with $i$ gives $J_i=[q_iG_i+(1-q_i)a_j]/2$, or $.970,.961$, respectively. Thus working $B$ before first news costs $\delta=2(J_A-J_B)=.018$ per unit of time.

A consol is neutral by Theorem~\ref{thm:main}. A lone trial has retirement value
\[
 w_i=\max\{c,[q_i\max(G_i,c)+(1-q_i)c]/2\}.
\]
The cutoffs are $61/60$ for $A$ and $1$ for $B$, below either success flow. Initially compare $c$ and $[q_i\max(G_i,c)+(1-q_i)w_j]/2$ over $i\ne j$. Subtracting net equity from $.970$ gives proceeds $.96c$ up to $c=1$, $.36+.60c$ from $1$ to $61/60$, and $.970$ thereafter.

Roll a zero-coupon face $P\le .970$ every $h>0$, writing $z=e^{-h}$. After success $i$, all future issue prices are at least $zP$ since even surrender recovers at least face. Keeping that success and renewing forever costs at most $\sum_{n\ge0}z^n(1-z)P=P$ at a due date. If $i$ is the best known success, $F\le G_i$ gives equality in the resulting bound on equity. With $t$ remaining, equity is therefore $G_i-Pe^{-t}$. With only trial $i$ live, testing beats surrender by possible income before maturity and beats parking by $q_i(G_i-Pe^{-t})-E_i(t)>0$ since equity $E_i(t)\le a_i$ and $P<G_i/2$. Thus $F=a_i$ there. Solving $E_i'=q_i(G_i-Pe^{-t})-2E_i$ from $E_i(0)=(a_i-P)^+$ gives
\[
 E_i(t)=a_i-q_iPe^{-t}+[q_iP-\min(P,a_i)]e^{-2t}.
\]
With both trials pending, equal report rates cancel current equity in the comparison. Substitution gives the advantage of $B$ over $A$,
\begin{equation}\label{eq:rolladv}
 -\delta+k(P)e^{-2t},\qquad k(P)=.2(P-.61)^+-.8(P-.90)^+.
\end{equation}
The scores are linear in effort, so discounted integration verifies optimality as in Appendix~\ref{app:maturity-exist}. Under either owner first news arrives at rate one and its expected successor value conditional on the reporting project and time is at least $2J_B$. Thus $F\ge J_B$ and unresolved renewal is strict for $P<J_B$.

Fix $.70\le D<.961$. At any face an unresolved firm strictly prefers testing to interim surrender since it can earn income before maturity. The event of no report has probability $z$ and the creditor then receives face or the intact firm worth $.970$. Thus $D\ge z^2\min(P,.970)$, forcing $P<.961$ for small $h$. Unresolved renewal is then strict and surrender recovers at most face. Hence $D/z\le P\le D/z^2$. Throughout this interval \eqref{eq:rolladv} selects $B$ strictly for sufficiently short loans, since $k(D)>\delta$ for $D>.70$ and $.70e^h>.61+.09e^{2h}$ for small positive $h$.

Let $u=.2hz$ and $w=.16[1-(1+h)z]$. By the two unit exponential work times these are the probabilities that only $B$ has reported and failed, or that both have failed, respectively. The lender receives $.61$ and zero in those events and face otherwise. Thus
\begin{equation}\label{eq:rollprice}
 D=z[(1-u-w)P+.61u],\qquad P=(D/z-.61u)/(1-u-w).
\end{equation}
This unique face tends to $D$ and exceeds $D/z$, so the same strict rankings apply, including at $D=.70$. Set $F=J_B$ before first news and $F=V$ thereafter, renew when $F\ge P$, surrender otherwise and quote expected receipts everywhere. Combined settlement is $F$ on renewal and $V$ on surrender, reproducing the proposed values. The operating comparisons verify equilibrium, and every matching equilibrium loses $.009$. The matching consol coupon is $D/.96$ for $D\le.96$ and $(D-.36)/.60$ above.

The lender advances funds before shareholders choose which trial to run. Failure of $B$ leaves the less valuable trial $A$ and transfers it to creditors at the next maturity if it remains unresolved. The loss depends on commitment to refinance. At an unresolved maturity paying off permanently yields $.970-P$ instead of $.961-P$. Only the first loan then distorts the order of work, and its loss vanishes as $h\downarrow0$.

At $P=.970$, $k(P)=.016<\delta$. The same construction with $A$ first and $F=V$ gives price $.970z(1-w)-.8hz^2(.970-.90)$, continuous from $.970$ to zero as tenor runs from zero to infinity. Thus some positive tenor raises any $0<D<.970$ efficiently.

At $P=.80$ a single bond has identical successor values, so both contracts favor $B$ for $0<t<t_*=\tfrac12\log(19/9)$ and $A$ above, tying at equality. Discounting and the probability of no report each contribute $e^{-s}$. With strict renewal before news, respective single and rolled losses are
\[
 \ell(h)=\delta\int_{(h-t_*)^+}^h e^{-2s}\,ds,\qquad
 \sum_{n\ge0}e^{-2nh}\ell(h)=\frac{\ell(h)}{1-e^{-2h}}.
\]
For $h\le t_*$ these are $.009(1-e^{-2h})$ and $.009$.

\section{Taxes, bankruptcy costs and leverage}\label{app:leverage}\label{sec:leverage}

This section extends Corollary~\ref{cor:price}. Leland (1994) prices a consol and chooses its coupon for a firm whose cash flow is given. When the firm also chooses its experiments, the classical bandit keeps his trade-off intact and gives it a product form.

Add two frictions to the benchmark of Section~\ref{sec:model}. The firm's operating receipts net of the coupon are taxed at rate $\vartheta\in[0,1)$, with full loss offsets; creditors' receipts are not taxed. At default a fraction $\omega\in[0,1]$ of the continuation value is lost, so that creditors receive $(1-\omega)(1-\vartheta)V_T$. Write $\Pi^i_m=\E_{x_i}[e^{-rT_i(m)}]$ for the factors in \eqref{eq:Pi}, so that $\Pi_m=\prod_i\Pi^i_m$, and
\[
 \zeta_i(m)=\frac{m}{\Pi^i_m}\,\frac{d\Pi^i_m}{dm}
\]
for the elasticity of project $i$'s stand-alone discount factor with respect to the retirement payment. In this section $S_c$, $B_c$ and $F_c=S_c+B_c$ are the after-tax values of equity, debt and the levered firm when shareholders follow the index allocation and default at $T^*$ in \eqref{eq:defaulttime}; with $\vartheta=\omega=0$ they are the values of Section~\ref{sec:model}.

\begin{proposition}[Debt prices and leverage]\label{prop:leverage}
\begin{enumerate}
\item[(a)] Under either condition of Theorem~\ref{thm:main}, the tax and the bankruptcy cost do not change shareholders' optimal operating and default policies, and every equity optimum is efficient.
\item[(b)] In the classical bandit, with $M=c/r$ and $k=(1-\omega)(1-\vartheta)$,
\begin{gather*}
 \E\bigl[e^{-rT^*}\bigr]=\Pi_M,\qquad
 \E\bigl[e^{-rT^*}V_{T^*}\bigr]=M\Pi_M-U_M,\\
 S_c=(1-\vartheta)(V-M+U_M),\qquad
 B_c=M(1-\Pi_M)+k(M\Pi_M-U_M),\\
 F_c=(1-\vartheta)V+\vartheta M(1-\Pi_M)-\omega(1-\vartheta)\bigl(M\Pi_M-U_M\bigr).
\end{gather*}
\item[(c)] Let $\vartheta+\omega>0$. If a coupon $c>0$ maximizes $F_c$, $\Pi_M>0$ and each $\Pi^i$ is differentiable at $M$, then
\begin{equation}\label{eq:leverage}
 \sum_{i=1}^N\zeta_i(M)=\frac{\vartheta}{\vartheta+\omega(1-\vartheta)}\cdot\frac{1-\Pi_M}{\Pi_M}.
\end{equation}
\item[(d)] Adding an independent rested project $j$ cannot lower $B_c$ at any coupon. If $\Gamma_j(x_j)\le c$, it leaves $\E[e^{-rT^*}]$ unchanged and lowers $F_c-(1-\vartheta)V$ by $\omega(1-\vartheta)\int_0^M\Pi_m(1-\Pi^j_m)\,dm$, where $\Pi_m$ is the product before $j$ is added.
\end{enumerate}
\end{proposition}

Part~(a) holds because the tax scales shareholders' receipts by $1-\vartheta$, coupon included, and the bankruptcy cost falls on creditors. Leverage changes when creditors take over and nothing else, and its only productive cost is the value lost at handover.

Part~(b) prices the claims from stand-alone numbers. The price of a dollar paid at default is the product of the projects' stand-alone prices: default comes when each project has reached its own retirement point, and the project clocks add up to calendar time. Without frictions, $B_c=M-U_M=\int_0^M(1-\Pi_m)\,dm$, the debt value of Corollary~\ref{cor:price}. When $B_c>0$, the credit spread is $c/B_c-r$.

Part~(c) is Leland's trade-off between the tax shield and the costs of default. Its left side is the elasticity of the price of default with respect to the coupon, and it adds up across projects. For the business alone, $\Pi^X_m=(rm/\chi x)^{\zeta_X}$ for $rm\le\chi x$, with constant elasticity $\zeta_X=\xi-1+2\mu/\sigma^2$, and, when $\vartheta>0$, \eqref{eq:leverage} gives $\Pi_M=1/\bigl(1+\zeta_X+\zeta_X\omega(1-\vartheta)/\vartheta\bigr)$, which is the price of default at the optimum of Leland (1994, equation (25)), with $\zeta_X$ in place of his $X$.

The debt of an experimenting firm is thus priced from its projects' stand-alone discount factors. At a given coupon, more independent projects never make debt riskier, while projects held in reserve below the coupon can raise the expected losses at default without delaying it.

\begin{proof}[Proof of Proposition~\ref{prop:leverage}]
(a) With full loss offsets, shareholders receive $1-\vartheta$ times their pre-tax receipts net of the coupon until default and nothing afterward, so for every policy and default time their value is $(1-\vartheta)\bigl(\E[R_T^\pi+e^{-rT}M]-M\bigr)$. The bankruptcy cost reduces only creditors' receipts. Shareholders' optimal policies are therefore those of Section~\ref{sec:model}, and Theorem~\ref{thm:main} applies to them.

(b) By Corollary~\ref{cor:price} and its proof in Appendix~\ref{app:neutralproof}, $\E[e^{-rT^*}]=\Pi_M$ and the shortfall \eqref{eq:policy-shortfall} of this equity optimum equals $U_M$, so $\E[e^{-rT^*}V_{T^*}]=M\Pi_M-U_M$. Equity is worth $(1-\vartheta)(W_M-M)=(1-\vartheta)(V-M+U_M)$, where $U_M=\int_0^M\Pi_m\,dm$ by \eqref{eq:mainproduct}. Creditors receive the coupon until $T^*$, worth $M(1-\Pi_M)$, and $(1-\omega)(1-\vartheta)V_{T^*}$ at $T^*$, which gives $B_c$; and $F_c=S_c+B_c$.

(c) By (b), $F_c=(1-\vartheta)V+\vartheta M-\bigl(\vartheta+\omega(1-\vartheta)\bigr)M\Pi_M+\omega(1-\vartheta)U_M$. Since $dU_M/dM=\Pi_M$ where $\Pi$ is continuous, the derivative of $F_c$ with respect to $M$ is
\[
 \vartheta(1-\Pi_M)-\bigl(\vartheta+\omega(1-\vartheta)\bigr)M\frac{d\Pi_M}{dM}.
\]
At a maximum with $M>0$ it vanishes. Dividing by $\Pi_M>0$ and by $\vartheta+\omega(1-\vartheta)>0$, and using $d\log\Pi_M/d\log M=\sum_i\zeta_i(M)$, gives \eqref{eq:leverage}. For the business alone, which satisfies \eqref{eq:CC} by Lemma~\ref{lem:exampleCC} with only the business operated, retirement for a payment $m$ comes when the cash flow first falls to $rm/\chi$, and the discount factor of a geometric Brownian motion to a lower barrier gives $\Pi^X_m=(rm/\chi x)^{\zeta_X}$, where $\zeta_X>0$ solves $\tfrac12\sigma^2\zeta(\zeta+1)-\mu\zeta-r=0$; by \eqref{eq:chi}, $\zeta_X=\xi-1+2\mu/\sigma^2$.

(d) Adding project $j$ multiplies $\Pi_m$ by $\Pi^j_m\in[0,1]$ for every $m$. Since $0\le k\le1$, $B_c=M-(1-k)M\Pi_M-k\int_0^M\Pi_m\,dm$ does not rise with $\Pi$ at any point, so $B_c$ cannot fall. If $\Gamma_j(x_j)\le c$, then $T_j(M)=0$ and $\Pi^j_M=1$, so $\E[e^{-rT^*}]=\Pi_M$ and the tax shield $\vartheta M(1-\Pi_M)$ are unchanged, while $M\Pi_M-U_M$ rises by $\int_0^M\Pi_m(1-\Pi^j_m)\,dm$.
\end{proof}

\end{document}